\documentclass[
 reprint,
 amsmath,amssymb,
 aps,
 superscriptaddress
]{revtex4-2}

\usepackage{graphicx}
\usepackage{dcolumn}
\usepackage{bm}
\usepackage{dsfont}
\usepackage{hyperref}
\usepackage[normalem]{ulem}

\usepackage[dvipsnames]{xcolor}

\newcommand{\subsectionn}[1]{\textit{#1}--}
\begin{document}

\title{{Dynamical heterogeneity as quasiparticle spectroscopy}}

\author{Malte Bieringer}
\address{Max Planck Institute for the Physics of Complex Systems, Nöthnitzer Str. 38, 01187 Dresden, Germany}

\author{Gianluca Teza}
\address{Max Planck Institute for the Physics of Complex Systems, Nöthnitzer Str. 38, 01187 Dresden, Germany}
\address{Dipartimento di Fisica, Università di Trieste, Strada Costiera 11, I-34151 Trieste, Italy}

\author{Claudio Castelnovo}
\address{TCM Group, Cavendish Laboratory, JJ Thomson Avenue, Cambridge CB3 0US, United Kingdom}

\author{Roderich Moessner}
\address{Max Planck Institute for the Physics of Complex Systems, Nöthnitzer Str. 38, 01187 Dresden, Germany}

\date{\today}

\begin{abstract}
{Dynamical heterogeneity, in which different regions of a system relax at different rates, is widely regarded as a hallmark of glass formation and incipient dynamical arrest.
Here we present a fully microscopic model in which it is equilibrium quasiparticle density fluctuations alone -- in the absence of quenched disorder, metastability, incipient dynamical arrest or a broad hierarchy of microscopic relaxation times --
which generate the  peak in the four-point dynamical susceptibility characteristic of dynamical heterogeneity. 
For the topological magnet known as spin ice, we obtain 
a simple yet quantitative theory, without freely adjustable parameters, of  line shape and temperature dependence of this susceptibility: it reflects 
quasiparticle nature, density and relaxation time, and it distinguishes diffusive from subdiffusive quasiparticle motion.
Our theory accounts for the recent experiments in the paradigmatic spin ice compound $\mathrm{Dy_2Ti_2O_7}$. 
More broadly, we present
dynamical heterogeneity as a practical signal of quasiparticle deconfinement -- a highly desirable goal in materials experiment and quantum simulations.
Our results extend the role of higher-order dynamical observables as simple yet powerful diagnostics of quasiparticle nature and properties, and suggest their use in an AI-enabled systematic materials discovery programme.  
}
\end{abstract}

\date\today
\maketitle

\subsectionn{Introduction}
Our knowledge of the phases of matter and their elementary excitations~\cite{Chaikin_Lubensky_1995} comes in large part from simple observables, such as magnetisation and spin-wave spectrum obtained in neutron scattering off a ferromagnet. However, many interesting and incompletely understood systems and phenomena require more complex, often spatiotemporal, probes -- especially when conventional, static local order is absent. These include 
supercooled liquids~\cite{DebenedettiStillinger2001,Kob1997},
ageing in glasses~\cite{CugliandoloKurchan1993},
classical and quantum spin liquids~\cite{Balents2010,Knolle2019review}, and topologically ordered states more broadly~\cite{Wen2017,Moessner_Moore_2021}. There, conventional observables often retain only averaged information
thereby degrading information on the nature of the phase, its quasiparticles and their dynamics.
Accessing such information experimentally is therefore a key objective.

A natural observable for this purpose is the four-point dynamical susceptibility $\chi_4(t)$, which encodes spatial correlations between temporal decorrelation events~\cite{Toninelli2005}.
This is a central and well-established tool in glass physics: its transient peak quantifies fluctuations among dynamical trajectories, and its growth upon cooling is  associated with increasingly cooperative dynamics on approaching vitrification~\cite{BerthierBiroli2011}.
Yet the peak itself is agnostic about the microscopic origin of those correlations. Indeed, phenomenological lattice models with independently diffusing pointlike mobile defects are sufficient to produce a pronounced nonmonotonic $\chi_4(t)$, whose complete lineshape encodes defect density and transport~\cite{Toninelli2005}.
For two decades, however, it has remained unresolved whether this mechanism~\cite{RitortSollich2003, Toninelli2005, Garrahan2002} could emerge directly from the equilibrium dynamics of a clean microscopic model -- with its excitations emerging from a many-body Hamiltonian rather than being imposed -- and quantitatively account for the full time dependence of $\chi_4(t)$.

The present study, which provides an affirmative answer to this question, is motivated by the twin challenges of, on one hand, understanding the properties of novel phases in and out of equilibrium at the same level of detail as conventional ones, and on the other the need to develop quantitative diagnostics of their existence and behaviour~\cite{Knolle2019review}. This is an urgent and timely endeavour: theoretically, the need for an excitation-sensitive, higher-order
probe was emphasized in recent work on unconventional
emergent gauge structures~\cite{gresista2026quantumcoulombliquids}; while experimentally, there has been a proliferation of experimental platforms on which such physics can be probed. Fourth-order correlations are accessible to NV-centre sensing~\cite{Meinel2022}, nonlinear magnetic responses resolvable by two-dimensional coherent spectroscopy~\cite{Lu2017}, and multipoint correlations reconstructible from microscopic snapshots in site-resolved
quantum simulators~\cite{GrossBloch2017, GoogleQuantum2025}.

Indeed, the first experimental investigation of dynamical heterogeneity in a topological magnet 
has only just appeared~\cite{Dasini2026}. 
The magnet in question is known as 
spin ice, which  hosts a Coulomb phase with fractionalised, dilute and pointlike emergent magnetic monopole excitations. Their motion flips strings of spins, thereby decorrelating the magnetic background~\cite{Ryzhkin2005, castelnovo2008magnetic, Jaubert2009, Hallen2022}.
The experiment on $\mathrm{Dy_2Ti_2O_7}$ obtained an  estimate of $\chi_4(t)$ which revealed a pronounced nonmonotonic signal whose peak grows upon cooling~\cite{Dasini2026}.
This observation was interpreted as the growth of spatially compact, cooperative regions on approach to vitrification~\cite{Kassner2015,Dasini2026}. 

A microscopic theory relating $\chi_4(t)$ to monopole statistics and dynamics is clearly highly desirable. Such a theory, in turn, 
could promote $\chi_4(t)$ into a quantitative  diagnostic of the underlying topological phase by effectively acting as a spectroscopy  of its quasiparticles.

\begin{figure*}[!t]
    \centering
    \includegraphics[width=\textwidth]{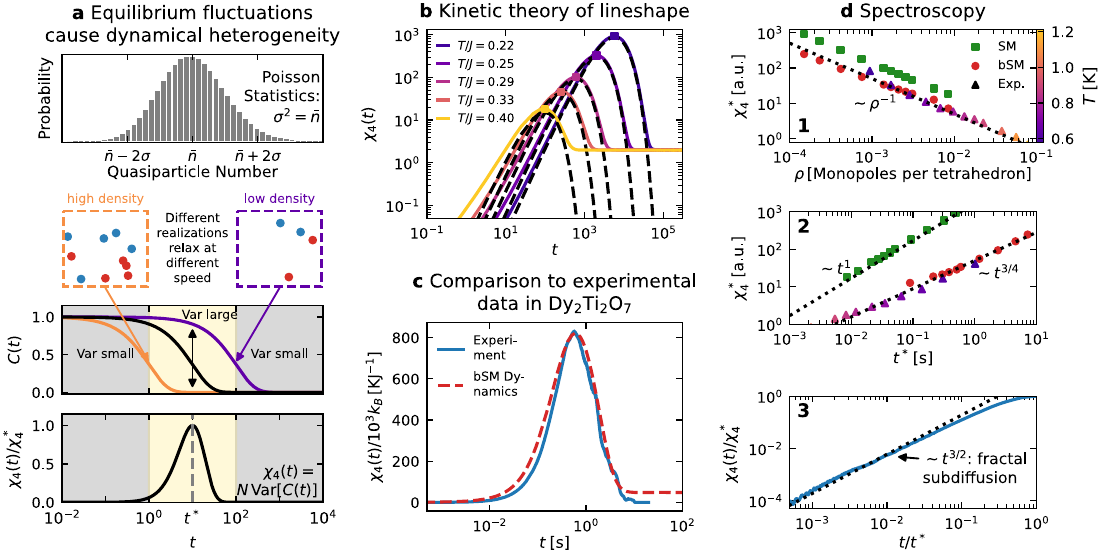}
    \caption{
    \textbf{Dynamical heterogeneity: origin, properties, and comparison to experiment.} 
    \textbf{a} Fluctuations of the instantaneous quasiparticle density produce different relaxation rates: configurations with more quasiparticles relax more rapidly.
    This generates a peak in $\chi_4(t)$ at the mean relaxation time $t^*$. 
    \textbf{b} Four-point dynamical susceptibility $\chi_4(t)$ for standard spin-ice dynamics at different temperatures (legend in units of $J$):
    Monte Carlo simulations (solid lines) compared to analytical model (dashed), without freely adjustable parameters.
    \textbf{c} Comparison of $\chi_4(t)$ inferred experimentally in $\mathrm{Dy_2Ti_2O_7}$ in Ref.~\onlinecite{Dasini2026} with simulations of beyond-standard-model (bSM) dynamics~\cite{Hallen2022}, 
    identifying the Monte Carlo time step as $\tau_0=85\mu s$~\cite{Hallen2022}. Data is scaled by its maximum value, and no fitting parameters are used. 
    \textbf{d} Spectroscopic information extracted from $ \chi_4$. \textbf{1} Peak height $\chi_4^{*}$ as a function of monopole density follows theoretically predicted scaling
    $\chi_4^{*} \propto \bar{\rho}^{-1}$ (dotted lines) in numerics and experiment.
    The monopole density for the experimental data was calculated according to Ref.~\onlinecite{Castelnovo2011} from the temperature in Kelvin (given in the colorbar), and the peak height of the experimental data was rescaled by a temperature-independent factor.
    \textbf{2} The scaling of the maximum peak height $\chi_4^*$ with the time $t^*$ 
    diagnoses nature of quasiparticle motion~\cite{Toninelli2005}: for diffusive monopoles, $\chi_4^* \sim t^*$, while for subdiffusive motion~\cite{Hallen2022} $\chi_4^* \sim (t^*)^{3/4}$, as borne out by the respective SM/bSM numerical results. The conversion from Monte Carlo time to seconds was done as in panel \textbf{c}, and rescaling of the peak height of the experimental data as in panel \textbf{d~1}.
    \textbf{3} Anomalous short-time growth further diagnoses subdiffusive motion: The experimental data (solid line) agrees with the prediction $\chi_4\sim t^{3/2}$ (dotted line).
    }
    \label{fig:mechanism_experiment}
\end{figure*}

Here, we provide such a {\it quantitative} theory. We study the setting of a disorder-free system in thermal equilibrium: for  the standard microscopic model of spin ice, we show that fractionalized magnetic monopoles generate the complete nonmonotonic $\chi_4(t)$ lineshape. The crucial ingredient is that {\it equilibrium} number density fluctuations lead to dynamical heterogeneity as the effect on the correlation decay, and hence peak height and location, is exponentially enhanced, see Fig.~\ref{fig:mechanism_experiment}~\textbf{a}.
Very remarkably,  the early-time growth of $\chi_4$ also diagnoses the subdiffusive motion \cite{Hallen2022} of the monopoles.
Simulations incorporating the material-specific kinetic constraint relevant to $\mathrm{Dy_2Ti_2O_7}$ then reproduce the experimentally-observed $\chi_4(t)$, again without adjustable parameters. 
The experimental $\chi_4(t)$ lineshape therefore requires no glass-specific or non-equilibrium collective dynamics: it is quantitatively accounted for by equilibrium  physics.

$\chi_4$ quasiparticle spectroscopy 
can even be used to extract information in equilibrium about fractionalization and deconfinement in $d\geq2$: direct analysis
of disordered but conventional Ising magnets shows the absence of such a peak, while  spin ice in $d=2$ and $\mathbb{Z}_2$ lattice gauge theories  exhibit an analogous phenomenology. While not an asymptotic probe, $\chi_4$ can nonetheless act as a {\it practical} diagnostic,  providing confinement information on shorter, often experimentally relevant, scales. 
This immediately suggests a role for $\chi_4$ in boosting searches, possibly automated \cite{carrasquilla2017machine,merchant2023scaling,szymanski2023autonomous}, for models and materials hosting exotic emergent low-energy physics. 

\subsectionn{Definition and intuition for $\chi_4$}
The main object of our study is defined as the spatial variance of a temporal autocorrelator $C(t)$~\cite{DONATI2002215}:
\begin{equation}
	\frac{\chi_4(t)}{N} = \operatorname{Var} C(t) = \left< C^2(t) \right> - \left< C(t) \right>^2 \ .
\label{eq:chi4def}
\end{equation}
For concreteness, we phrase the following discussion in terms of Ising spins $S_i=\pm1$, where $i=1\ldots N$ denotes the spin's location on a regular lattice 
of $N$ sites, while 
\begin{equation}
    C(t) = \frac{1}{N} \sum_{i=1}^N S_i(t) S_i(0)\ .
    \label{eq:spin_autocorrelation}
\end{equation}
$C(t)$ without angular brackets refers to a single realization of the stochastic spin flip dynamics, while
angular brackets $\left< \cdot \right>$ denote the average over trajectories.

To gain an intuition of how $\chi_4$ probes the joint dynamics of regions of correlated spins, one can suggestively define $S_{ij}=S_iS_j$ so that 
\begin{equation}
N \chi_4(t)= \sum_{i,j=1}^N\left<S_{ij}(t)S_{ij}(0)\right>-\left< \sum_{i=1}^N S_i(t)S_i(0)\right>^2
\label{eq:chi4_intuition}
\end{equation}
This quantity vanishes at $t=0$ trivially, as the two terms are both maximal, and cancel; it is a (small) constant due to the discrete nature of the spins at $t\rightarrow\infty$. 
Crucially, at intermediate times $\chi_4$ can grow as the first term decays more slowly than the second one: when correlated -- and hence, in a liquid, spatially proximate -- spins $i,j$  {\it both} flip, $S_{ij}$ remains unchanged, so that the second term, but not the first, is degraded.  As we will see below, the rate of such joint flips can be exponentially sensitive to quasiparticle density fluctuations, whence the dynamical heterogeneity diagnosed by $\chi_4$. 

\subsectionn{Microscopic model}
\begin{figure*}
    \centering
    \includegraphics[width=\linewidth]{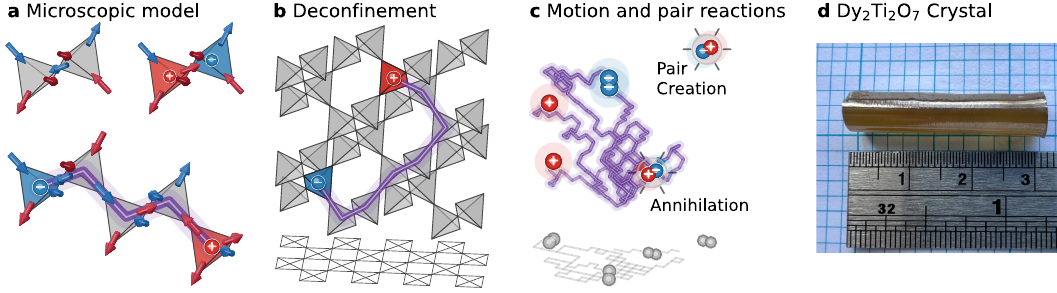}
    \caption{\textbf{Mapping from spins to quasiparticle gas.} \textbf{a} Top left: In the ground state every tetrahedron fulfills the ice-rule.
    Arrows denote spins, and the color encodes the Ising variable $\pm 1$ (namely, pointing into or out-of tetrahedra).
    Top right: A single spin flip in the ground state creates a monopole-antimonopole pair with energy cost $4J$.
    Bottom: The magnetic monopoles can hop via spin flips of adjacent spins, leaving behind a Dirac string of flipped spins (drawn in purple).
    This occurs without any further energy cost: the original spin flip excitation fractionalises into two independent quasiparticles.
    \textbf{b} After coarse-graining the spins, one can describe the state by considering the monopoles as point-like, charged quasiparticles of a lattice gas in a vacuum of neutral tetrahedra. 
    \textbf{c} 
    These deconfined quasiparticles are created and annihilated in (nearest-neighbour) pairs, and move (sub-)diffusively. 
    \textbf{d} Photo of a  $\mathrm{Dy_2 Ti_2 O_7}$ crystal. Courtesy of Dharmalingam Prabhakaran.}
    \label{fig:pyrochlore_schematic}
\end{figure*}
Spin ice is an Ising antiferromagnet on the pyrochlore lattice. We model its behaviour using the nearest-neighbour spin ice Hamiltonian
\begin{equation}
    \mathcal{H} = J \sum_{\langle i,j \rangle} S_i S_j = 2 J \sum_\alpha q_\alpha^2 + \mathrm{const.}
    \label{eq:H_spinice}
\end{equation}
The first sum is over the nearest neighbour bonds $\langle i,j \rangle$ of the pyrochlore lattice, while the second  is over tetrahedra $\alpha$ (see Fig.~\ref{fig:pyrochlore_schematic}~\textbf{a}); the charge of a tetrahedron is $q_\alpha = \sum_{i \in \alpha} S_i/2 = 0,\pm1,\pm2$.
In the ground states, all tetrahedra fulfill the ice rule, $q_\alpha=0$ \cite{Anderson1956, BramwellGingras2001}.
The ground state entropy is extensive.
A single spin flip excitation above any ground state creates two charged tetrahedra $q=\pm 1$. These are deconfined: a spin flip fractionalizes into two independent quasiparticles (customarily referred to as magnetic monopoles)~\cite{castelnovo2008magnetic, Castelnovo2012}. These can be separated at finite cost in energy, as the energy only depends on the total number of monopoles (where a single monopole has energy cost $2J$), not on their locations.

For the dynamics, we employ the so-called standard model comprising stochastic spin flips~\cite{Jaubert2009}. It has one fundamental timescale, namely the spin flip attempt rate, which we set to $\tau_0 = 1$. Acceptance of a spin flip attempt is subject to a Metropolis criterion; concretely, a spin flip 
either moves a monopole between adjacent tetrahedra at no cost in energy; or it results in the creation of a monopole-antimonopole pair, Fig.~\ref{fig:pyrochlore_schematic}~\textbf{a}, with an acceptance probability $1/\tau_1 = e^{-4J/T}$. The creation of a doubly charged monopole is thermally strongly suppressed at low temperature. 
If a spin flip moves two monopoles of opposite charge on top of one another, they annihilate.
Crucially, it is principally the magnetic monopole motion that generates the spin dynamics.

\subsectionn{Numerical results and analytical model}
Fig.~\ref{fig:mechanism_experiment}~\textbf{b} presents $\chi_4(t)$, computed numerically  for the model Hamiltonian Eq.~\eqref{eq:H_spinice} using classical Monte Carlo (see App.~\ref{app:numerics}). 
This we compare to our analytical model, described in the Methods section (App.~\ref{app:theory}):
\begin{equation}
    \chi_4(t) = 2 \bar{\rho} \gamma^2 \tau_n \left[ t + \tau_n \left( e^{-\frac{t}{\tau_n}} -1\right) \right] e^{-2 \gamma \bar{\rho} t} \ .
    \label{eq:chi4_tl}
\end{equation}
These show excellent agreement over the range of sampled temperatures! We emphasise that the comparison 
in Fig.~\ref{fig:mechanism_experiment}~\textbf{b} does not contain any fitting parameters: while Eq.~\eqref{eq:chi4_tl} requires the mean monopole density $\bar{\rho}$, the timescale of its fluctuations, $\tau_n$, and the monopole diffusion constant, $\gamma$, as input parameters, these are determined independently from the time series of the monopole density and of the mean autocorrelation $\left< C(t) \right>$, see App.~\ref{app:numerics}.

The simplicity of our model, 
which treats the monopole fluctuations as a Markovian Ornstein-Uhlenbeck process, allows to identify the crucial ingredient for the peak in $\chi_4$: the decay of correlations depends exponentially sensitively on the local monopole density. 
The latter's fluctuations are thus exponentially weighted, causing different regions/realisations of the system to relax at different rates -- hence the dynamical heterogeneity.

This heterogeneity is transient: it only exists up to the timescale for creation/annihiliation events and diffusion to wash out  monopole density fluctuations.

The maximum $\chi_4^*$ is reached at time $t^*$, which is related to the relaxation time, and it simply encodes the quasiparticle density:  $\chi_4^* \sim \bar{\rho}^{-1}$, 
Fig.~\ref{fig:mechanism_experiment}~\textbf{d}1. The exponential sparsity of gapped quasiparticles at low temperature translates into the Arrhenius scaling $\chi_4^* \sim e^{2J/T}$. 
In the glass literature, $\chi_4^*$ is well-known to define a so-called correlation volume~\cite{Bennemann1999, DONATI2002215,berthier2005science}, which can easily be rationalised in the present setting also:
each monopole is responsible for decorrelating the spins which are closest to it, which defines the volume $\bar{\rho}^{-1}$. 

\subsectionn{Experiment  on $\mathrm{Dy_2Ti_2O_7}$ and microscopic dynamics} Our theory yields quantitative agreement with the data of the pioneering study in Ref.~\onlinecite{Dasini2026}. This measured the fluctuations of spontaneous magnetization and extracted a lower bound on $\chi_4$, Fig.~\ref{fig:mechanism_experiment}~\textbf{c}. For a detailed comparison with our numerics, it is necessary to refine the model used for the dynamics and incorporate the fact that a fraction of spins exhibits a much slower spin flip attempt rate on account of being subjected to a near-vanishing transverse field. 
This `beyond standard model' (bSM) dynamics  was demonstrated in  Ref.~\onlinecite{Hallen2022} to account for  the magnetic noise measurements of Ref.~\onlinecite{Samarakoon2022_anomalous_noise}. 

Likewise, our bSM numerical data  agree very well with the experiment (see Fig.~\ref{fig:mechanism_experiment}~\textbf{c}), without fitting parameters up to the unknown overall amplitude of the signal, see App.~\ref{app:bsm_validity}. This quantitative agreement underpins the use of $\chi_4$ as quasiparticle spectroscopy.

\subsectionn{Quasiparticle spectroscopy} Note the  combination of sensitivity and robustness: changing from SM to bSM alters quantitative features like relaxation time, peak height, short time growth and scaling exponents~\cite{Toninelli2005} (see detailed analysis below), but not the fundamental connection between monopole density fluctuations and the peak in $\chi_4$. It is in this sense that $\chi_4$ performs quasiparticle spectroscopy. 

Concretely, it also is a practical indicator of the presence of fractionalisation, as discussed in more detail below. Here, we first show that properties of a single quasiparticle can be read  both from  the short time growth of $\chi_4$, and from the scaling of the peak height $\chi_4^*$ with the time $t^*$ when the peak is reached--the combination of the two thus even provides an internal consistency check. 

To see this, we define the dynamical exponent of the quasiparticle dynamics,
$z$, via the scaling of the mean-square-displacement (MSD) of a quasiparticle with time: $\mathrm{MSD}(t) \sim t^{2/z}$. 
Its value can be extracted from the scaling of $\chi_4^* \sim (t^*)^\lambda$: in $d$ dimensions, $\lambda=1$ if $d>z$, and $\lambda=d/z$ if $d<z$~\cite{Toninelli2005}. 

This prediction matches the data in Fig.~\ref{fig:mechanism_experiment}~\textbf{d}2.
In SM dynamics, monopole motion is diffusive ($z=2$, i.e., $\lambda=1$), while in bSM dynamics the  effective model for monopole motion is diffusion on a 3D percolation cluster~\cite{Hallen2022} with $z \approx 4$, giving $\lambda \approx 3/4$.
This is validated by the experimental data (see Fig.~\ref{fig:mechanism_experiment}~\textbf{d}2), which exhibits the same scaling $\chi_4^* \sim (t^*)^{3/4}$.

\begin{figure}
    \centering
    \includegraphics[width=\linewidth]{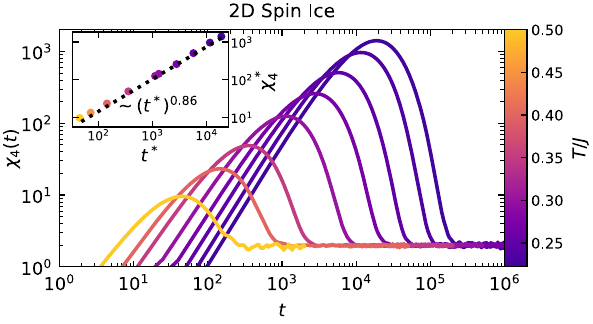}
    \caption{$\chi_4$ in 2D spin ice with $N=4\cdot128^2$ spins. The inset shows the scaling of $\chi_4^*$ with the relaxation time $t^*$, comparing to the theoretical prediction $\chi_4^* \sim \left( t^*\right)^{0.86}$ from Ref.~\onlinecite{Chakraborty25}.}
    \label{fig:2d_spinice}
\end{figure}

As promised, the initial short-time growth of $\chi_4$ yields consistent information: 
for diffusive particles ($z=2$) in dimension $d>2$, $\chi_4 \sim t^2$ (logarithmic corrections appear for $d=2$); and for subdiffusive particles (if $z>d$) the growth is $\chi_4 \sim t^{2d/z}$~\cite{Toninelli2005}.
Fig.~\ref{fig:mechanism_experiment}~\textbf{d}3 shows the experimental short-time growth of $\chi_4$, 
which matches well the theoretical prediction $t^{3/2}$. 
As an aside, we note that in the 2D version of spin ice, the scaling exponent of the monopole MSD was found to be $2/z \approx 0.86$ \cite{Chakraborty25}.
This in turn agrees with the scaling $\chi_4^* \sim (t^*)^{d/z}$ discussed above, see Fig.~\ref{fig:2d_spinice} inset.

\begin{figure*}
    \centering
    \includegraphics[width=\textwidth]{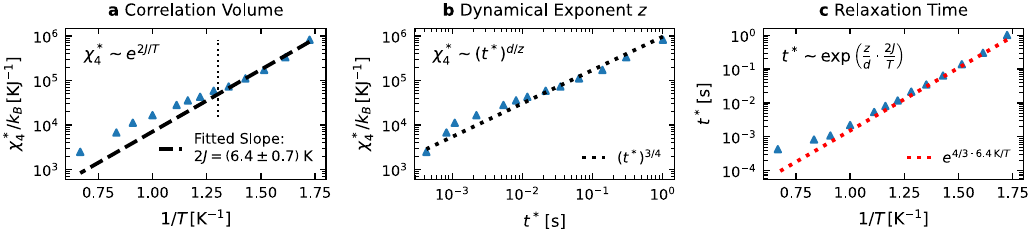}
    \caption{Dynamical heterogeneity and connection between monopole energy and relaxation time. All data points in this figure are from Ref.~\onlinecite{Dasini2026}. \textbf{a} The peak height $\chi_4^*$ as a function of temperature allows determination of the single monopole energy. It was determined via Arrhenius fit in the regime of validity of bSM dynamics (to the right of the dotted line) to be $2J = \left(6.4 \pm 0.7\right) \, \mathrm{K}$. The uncertainty is the root mean square of the statistical uncertainty of the least-squares fit, and a systematic uncertainty, estimated as the standard deviation of the slopes obtained by varying the lower limit of the fit window.
    \textbf{b} $\chi_4^*$ scales with a power law of peak time $t^*$ (equivalent to relaxation time) given by the dynamical exponent $z \approx 4$ of the monopoles. The power law $(t^*)^{3/4}$ is shown as guide to the eye. \textbf{c} The relaxation time $t^*$ as a function of temperature is determined by both monopole energy and dynamics: it is an Arrhenius law with slope $2Jz/d$, shown as guide to the eye.}
    \label{fig:spectroscopy}
\end{figure*}

\subsectionn{Renormalised Arrhenius Scaling}
These insights lead us to a remarkably elegant resolution of a long-standing puzzle:
the relaxation time in the spin ice compound $\mathrm{Dy_2 Ti_2 O_7}$, observed both experimentally and numerically, diverges more rapidly than an Arrhenius-law estimate based on the monopole density would dictate, see e.g.\ Refs.~\onlinecite{Snyder2004, Hallen2022}. The reason is that the dynamical exponent $z$ `renormalises' the argument of the exponential for the relaxation time by a factor $z/d$ compared to that for the monopole density: while the slope of $\log \chi_4^*$ vs.\ $1/T$ determines the monopole creation energy to be $2J = 6.4 \, \mathrm{K}$ (Fig.~\ref{fig:spectroscopy}~\textbf{a}), the scaling exponent of $\chi_4^*$ vs.\ $t^*$ yields the dynamical exponent (Fig.~\ref{fig:spectroscopy}~\textbf{b}). 
The resulting relaxation time is then an Arrhenius law with slope $2 J z/d$. This  renormalised expression agrees excellently with the data, see Fig.~\ref{fig:spectroscopy}~\textbf{c}.

\subsectionn{A practical 
fractionalization diagnostic}

\begin{figure*}
    \centering
    \includegraphics[width=\linewidth]{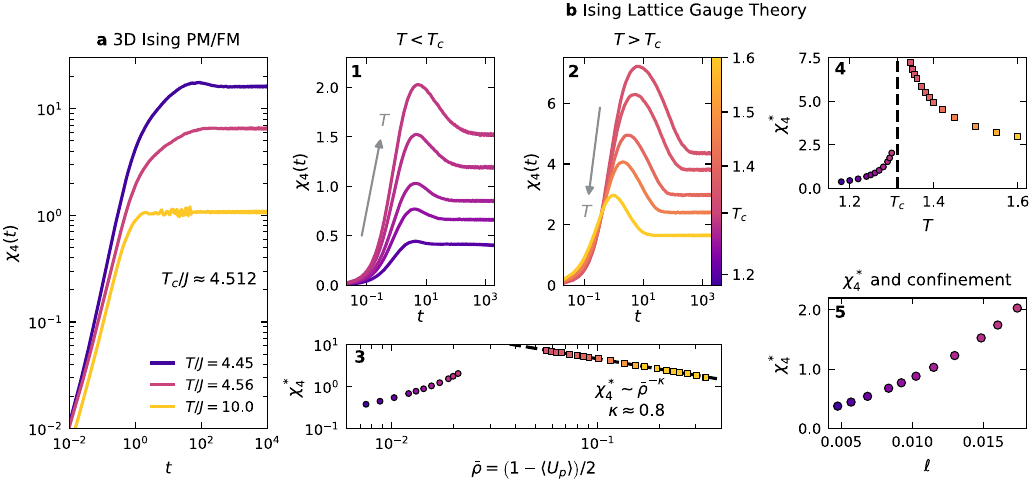}
    \caption{$\chi_4$ as practical fractionalisation diagnostic. \textbf{a} Ising model on the simple cubic lattice, with $N = 36^3$ spins. $\chi_4$ does not exhibit a discernible peak. \textbf{b} $\chi_4$ in the Ising lattice gauge theory with $N=3\cdot27^3$ spins. On both sides of the confinement transition $T_c$, $\chi_4$ exhibits a peak (\textbf{1} and \textbf{2}). However, the two phases show different scaling of $\chi_4^*$ with, respectively, defect density (\textbf{3}) and temperature (\textbf{4}). \textbf{5} Below the confinement transition, $\chi_4^*$ follows  the confinement length.
    }
    \label{fig:fm_and_lgt}
\end{figure*}

The detection of confinement has been a long-standing and notoriously difficult problem, requiring non-local observables
or even ratios thereof~\cite{Wegner1971,Wilson1974,FredenhagenMarcu1986,Gregor2011}, which are in many instances difficult to access  computationally and experimentally.

What is hence needed is a more practical measure which, at least on some pertinent length- and time-scales, detects the presence of deconfined excitations. Our results show that is what an analysis of $\chi_4$ can provide.

We proceed in two steps. First, we argue that a peak in $\chi_4$ is a direct indicator of exotic physics, in that {\it conventional} magnets, such as a simple Ising paramagnet, exhibit an entirely different lineshape, even close to criticality, through mechanisms we explain.
Second, in order to isolate the diagnostic of deconfinement 
from the emergence of the gauge theory itself, we analyse the lineshape of $\chi_4$ directly in Wegner's Ising gauge theory~\cite{Wegner1971}, the paradigmatic gauge model. 
We concretely show how the emergence of a confinement length shorter than the mean separation of excitations manifests itself in $\chi_4$.

The first point, $\chi_4$ as indicator of exotic physics, is evidenced for the concrete case of a standard Ising model in 3D, in both ferro- and paramagnetic phases.
If conventional long-range order is present, standard and simple diagnostics  yield a full characterisation of the underlying phase of matter, such as order parameter and  two-point function $\left\langle S_i S_j \right\rangle$ probed, e.g., in neutron scattering experiments.
For completeness, if one anyway analyses $\chi_4(t)$, it exhibits a plateau for large times, whose height is determined by the aforementioned observables.
Preceding to the plateau, there can be a peak which is small on the scale of the plateau height, see Fig.~\ref{fig:fm_and_lgt}~\textbf{a}.

It is for phases of matter \emph{without} conventional ordering that $\chi_4$ comes to its own: it is of use to distinguish topological magnets from simple disordered phases, such as the Ising paramagnet. 
Throughout a simple paramagnetic phase $\chi_4(t)$ increases monotonically up to an infinite time plateau, see Fig.~\ref{fig:fm_and_lgt}~\textbf{a}.
The reason is that conventional paramagnets have a \emph{static} notion of correlations through the correlation length $\xi$, defined by the decay of $\left\langle S_i S_j \right\rangle$.
This lengthscale is then also reflected in the dynamics, and in particular in $\chi_4$, through the notion of a dynamical correlation volume~\cite{Bennemann1999,DONATI2002215,Toninelli2005,berthier2005science}, whose value is set by $\xi$, and which in turn determines  the plateau height of $\chi_4$, see App.~\ref{app:plateau}.
The monotonic increase of $\chi_4$, as opposed to the presence of a maximum $\chi_4^*$,  marks a qualitative distinction from topological magnets with their emergent gauge structure, like spin ice, or the gauge theory discussed next.

Second, in order to infer information on confinement, a more model dependent analysis is called for.
We exemplarily study Wegner's paradigmatic 3D Ising lattice gauge theory~\cite{Wegner1971}.
Just like spin ice, it has deconfined excitations, and in addition, it has a well-understood confinement transition. The gauge theory differs from spin ice in that the gauge structure is not emergent but an explicit microscopic ingredient, and its excitations are more naturally thought of as fluxes rather than charges. 
This setting allows us to crisply identify what happens to the peak height $\chi_4^*$ on either side of the confinement transition, Fig.~\ref{fig:fm_and_lgt}~\textbf{b}. In the deconfined phase, $\chi_4^*$ encodes the mean separation between excitations, just as described for spin ice above.  By contrast, in the confined phase, it is a measure of the confinement length: physically, this length encodes over what distance an excitation can act autonomously. 

To see this, consider Wegner's gauge theory~\cite{Wegner1971}:
\begin{equation}
    \mathcal{H} = -J \sum_p U_p = -J \sum_p \prod_{i \in \partial p} S_i,
    \label{eq:H_lgt}
\end{equation}
where Ising degrees of freedom, $S_i = \pm 1$, are placed on the links of a simple cubic lattice, and their interaction ($J>0$) is the product of the the four $S_i$ on the perimeter $\partial p$ of a given square plaquette $p$. Further details on this model are given in App.~\ref{app:lgt}.
The dynamics are again modeled as single spin flips subject to a Metropolis acceptance criterion.

Above $T_c$, $\chi_4^* \sim \bar{\rho}^{-\kappa}$ (see Fig.~\ref{fig:fm_and_lgt}~\textbf{b}3), where $\kappa \approx 0.8$ is known to be model dependent~\cite{Toninelli2005}, and $\bar{\rho} = \left( 1 - \left\langle U_p \right\rangle \right)/2$ is the  excitation density.
By contrast, below $T_c$ (see again Fig.~\ref{fig:fm_and_lgt}~\textbf{b}3) the lengthscale of correlated relaxation is controlled by the confinement length $\ell$. 
Physically, this reflects the non-vanishing string tension of flux loops in the confined phase. 
$\ell$ was computed as described in App.~\ref{app:ell}. Fig.~\ref{fig:fm_and_lgt}~\textbf{b}5 shows a clear, monotonic correlation between $\chi_4^*$ and $\ell$. 
While $\chi_4^*$ increases with temperature, and hence decreasing confinement length, in the confined phase, the opposite happens with decreasing excitation density in the deconfined phase: $\chi_4^*$ and its scaling with temperature gives the advertised practical diagnostic of confinement.

The case of 2D spin ice, also known as the six-vertex model, Fig.~\ref{fig:2d_spinice}, shows the power and limitations of this approach.
It exhibits a two-dimensional emergent gauge structure, the height field~\cite{Moessner2004PlanarPyrochlore}, in which excitations are marginally confined through a two-dimensional (logarithmic) Coulomb interaction. Here, $\chi_4^*$ does correctly encode the density of the excitations, but in practise fails to diagnose their eventual marginal confinement on asymptotically long lengthscales.

\subsectionn{Discussion and outlook}
We have presented $\chi_4(t)$ as a higher-order observable and shown how it encodes information on phase structure and quasiparticle  properties of many-body systems. This quantity has been well-studied in the glass literature, under the heading of dynamical heterogeneity. We note that our work closes the search for a fully microscopic model underpinning the detailed defect phenomenology formulated in Refs.~\onlinecite{RitortSollich2003,Toninelli2005}.
To complement the present study, a detailed analysis of $\chi_4$ in the full known zoology of spin and other lattice models is highly desirable.

We have argued that $\chi_4$ is of particular use for models and materials suspected of exhibiting emergent gauge structures underpinning fractionalisation and deconfinement, where it can act as a practical diagnostic.
In particular, existence and temperature dependence of a peak $\chi_4^*$ can be used as a criterion to identify compounds with exotic behaviour. Such a diagnostic, combining qualitative and quantitative features, in particular suggests itself as an automatable, relatively simple diagnostic for  high-throughput AI-automated models and materials discovery programs of the type prominently outlined in \cite{carrasquilla2017machine,merchant2023scaling,szymanski2023autonomous}. 

Substantial efforts have been devoted to investigate dynamical heterogeneity in a quantum setting~\cite{cech2026glassydynamicssoftenedkinetic}, with experimental realisations in synthetic quantum platforms \cite{Li2026quantumeast}. The microscopic understanding provided by our work offers a direct route to identifying and experimentally probing quantum systems that, without explicit kinetic constraints, exhibit dynamical heterogeneity.

Following this reasoning, quantum magnets exhibiting unconventional emergent gauge structures \cite{Pretko2020,gresista2026quantumcoulombliquids} are a promising research direction: do there exist further specific signatures of a non-Abelian, or fractonic, nature of excitations in $\chi_4$?
On the materials experiment side, it would be of interest to measure higher-order spatiotemporal correlators such as  $\chi_4$ in candidate {\it quantum} spin liquids, be it of the Kitaev or Dirac types~\cite{KITAEV2006, Hermele2004DiracQSL}, for which diagnostics have been in short supply \cite{Knolle2019review,gresista2026quantumcoulombliquids}.

Indeed, beyond the estimates of  $\chi_4$ obtained in the pioneering experiments of Ref.~\onlinecite{Dasini2026}, further experimental access is provided by other probes. 
For example, modern NV center detectors offer high sensitivity to magnetization changes and good spatiotemporal resolution, potentially allowing access to the four--point correlation function $G_4(\vec{r},t)$ (as defined in Ref.~\onlinecite{Toninelli2005}) that is connected to $\chi_4(t)$.
This enables experiments on condensed matter systems that reach beyond bulk measurements.
Also, tracking of single spin flips in a magnet is no longer entirely beyond experimental capability~\cite{Neethirajan2023NV,Rovny2024}.
In analog or digital quantum simulations of lattice gauge theories, accessible in cold atoms~\cite{Aidelsburger2021,Halimeh2025}, Rydberg atoms~\cite{GonzalezCuadra2025} or quantum computers~\cite{Meth2025}, $\chi_4$ could also act as a simpler fractionalisation diagnostic than the Fredenhagen-Marcu parameter~\cite{Gregor2011,Semeghini2021}.

The microscopic understanding developed here establishes $\chi_4$ as a practical and experimentally accessible probe of the emergent organisation of matter.
Connecting glassy relaxation with fractionalisation and confinement allows this new perspective to span across soft and hard condensed matter, reaching all the way into high energy physics.
Microscopic understanding, experimental accessibility and breadth of application provide a rare and compelling perspective for the systematic search for new models and materials exhibiting  unconventional physics.

\textbf{Acknowledgements} --- 
We thank Juan P. Garrahan for an inspring conference talk which motivated this project.
This work was supported in part by the Engineering and Physical Sciences Research Council (EPSRC) grant No.~EP/V062654/1 (CC), and the Deutsche Forschungsgemeinschaft via the cluster of excellence ctd.qmat (EXC 2147, project-id 390858490) and  SFB 1143 (Project-ID No. 247310070).

\newpage
\appendix

\section{Numerical methods and determination of monopole parameters}
\label{app:numerics}

\begin{figure}[h]
    \centering
    \includegraphics[width=\linewidth]{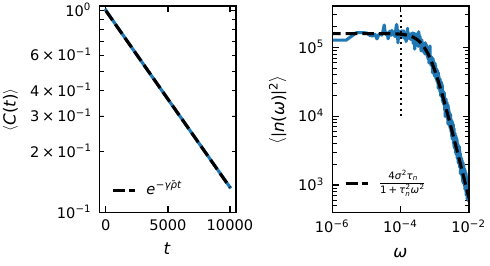}
    \caption{Determination of monopole parameters, exemplarily shown for spin ice with SM dynamics at $T/J=0.23$. $\gamma$ is extracted from the slope of the mean autocorrelation (left panel), and $\tau_n$ from the plateau height of the power spectrum of the monopole number (right panel). The plateau height is taken as average signal for frequencies below the vertical dotted line.}
    \label{fig:sup_parameters}
\end{figure}

The dynamics of spin ice is numerically simulated using a standard waiting time Monte Carlo algorithm. The lattice is prepared in a state that obeys the ice rule. Every spin is assigned its lifetime $\tau(S_i) = e^{\Delta E / T}$, where $\Delta E$ is the energy cost associated with this spin flip. The actual decay time is then a random number drawn from the distribution $p(t_f) = \tau^{-1}(S_i) e^{-t_f / \tau(S_i)}$. Out of the $N$ available spins, the one with the shortest decay time $t_f$ is flipped. The overall simulation time is advanced $t \rightarrow t + \mathrm{min} \,t_f$, and for the spins neighbouring the flipped spin, lifetimes and decay times $t_f$ are recomputed and added to the simulation time $t_f' = t + t_f$. Then, the spin with the smallest decay time is flipped and the process is iterated. The system evolves for a certain equilibration time, until the monopole number (starting from zero) has reached its steady state. In every measurement the spin configuration is saved, yielding a time series of spin ice states, denoted by the vectors $\vec{S}(t) = (S_1(t), ..., S_N(t))$. The moments of the autocorrelation are obtained as
\begin{equation}
    \left< C^k(t) \right> = \frac{1}{T-t} \sum_{\tau=0}^{T-t} \left( \frac{1}{N} \vec{S}(\tau) \cdot \vec{S}(t + \tau) \right)^k \ ,
\end{equation}
where $T$ is the overall measurement time. 

As the dynamics is ergodic in both SM and bSM, the time averages we compute are equal to the ensemble averages. In order to obtain good statistics, the length of a time series was chosen to be $\sim 10^3$ relaxation times. The mean monopole number $\bar{n}$ is taken directly from the time series, as well as its variance $\sigma^2$. The relation $\bar{n} = \sigma^2$ holds within approx. $5 \%$, therefore we do not take $\sigma^2$ as an independent parameter. The slope of the mean autocorrelation $\mathrm{log} \left< C(t) \right> = - \gamma \bar{n} t / N$ can be used to determine $\gamma$. The correlator Eq.~\eqref{eq:mono_noise} translates to a Lorentzian power spectrum 
\begin{equation}
    \left< \left| n(\omega) \right|^2 \right> = \frac{4 \sigma^2 \tau_n}{1 + \omega^2 \tau_n^2} \ .
\end{equation}
The relaxation time $\tau_n$ is most accurately determined by the plateau height (see Fig.~\ref{fig:sup_parameters}) instead of fitting the full Lorentzian.

\section{Derivation of analytical model}
\label{app:theory}

The decay rate of the spin autocorrelation scales with the number of quasiparticles.
In particular, for nearest neighbour spin ice with average monopole number $\bar{n}$, in SM dynamics we have $\left< C(t)\right> = \exp \left( -\gamma \bar{n} t / N\right)$~\cite{Ryzhkin2005}, where $\gamma$ plays the role of the monopole diffusion constant.

The monopole number $n(t)$ fluctuates due to thermal creation and annihilation events, and therefore a specific realization of the stochastic process $n(t)$, has a related spin autocorrelation
\begin{equation}
	\begin{split}
		\frac{\mathrm{d}C}{C} &= - \frac{\gamma}{N} n(t) \mathrm{d}t \\
		C(t) &= \exp \left[ - \frac{\gamma}{N} \int_0^t n(t') \mathrm{d} t' \right] \equiv e^{-\Gamma(t)} \ .
	\end{split}
\end{equation}
This defines a stochastic process $\Gamma(t)$, whose expectation values over exponentials  yields
\begin{equation}
	\frac{\chi_4(t)}{N} = e^{-2 \gamma \bar{n} t / N +  \mathrm{Var} \, \Gamma(t) } \left( e^{\mathrm{Var} \, \Gamma(t) } -1\right)\ .
    \label{eq:chi4_full}
\end{equation}
The variance of $\Gamma(t)$  encodes the time-dependent fluctuations $\delta n(t) = n(t) - \bar{n}$ of the monopole number:
\begin{equation}
	\operatorname{Var} \Gamma(t) = \frac{\gamma^2}{N^2} \int_0^t \mathrm{d}t_1 \int_0^t \mathrm{d}t_2 \left\langle \delta n(t_1) \delta n (t_2) \right\rangle\ .
\end{equation}

In a mean-field treatment of the underlying reaction-diffusion process, see App.~\ref{app:rate_eq}, this takes the form:
\begin{equation}
    \left\langle \delta n (t) \delta n (0) \right\rangle = \sigma^2 e^{-t/\tau_n} \ ,
    \label{eq:mono_noise}
\end{equation}
with relaxation time $\tau_n^{-1} = 2 \sqrt{k_{\mathrm{eff}} / \tau_1} \sim e^{-2J/T}$ and variance $\sigma^2 = \bar{n} \sim N e^{-2J/T}$.
Here 
$k_{\mathrm{eff}} \propto D$, with a proportionality coefficient of $\mathcal{O}(1)$, 
is the effective reaction rate for pair annihilation and $D$ is the monopole diffusion constant. $\tau_n$ can be interpreted as average monopole lifetime.

In the reaction-diffusion model, $\bar{n}/N$ and $\tau_n$ are not independent, as the mechanism that determines the lifetime is the time that particles need to travel the mean inter-particle spacing to encounter an antiparticle to annihilate with.
As shown in App.~\ref{app:rate_eq}, $\delta n(t)$ is an Ornstein-Uhlenbeck process, which implies that the probability distribution $P[\delta n]$ is Gaussian.
The fact that the variance equals the mean reflects the Poissonian nature of pair creation events.
The Gaussianity of $n(t)$ justifies considering the cumulant expansion Eq.~\eqref{eq:chi4_full} only up to second order.
Eq.~\eqref{eq:mono_noise} then results in the expression
\begin{equation}
	\mathrm{Var} \, \Gamma(t) = \frac{\gamma^2 \sigma^2}{N^2} \: 2 \tau_n \left[ t + \tau_n \left( e^{-\frac{t}{\tau_n}} -1\right) \right] \ .
\end{equation}
Rewriting in terms of mean monopole density $\bar{\rho}=\bar{n}/N$ and then taking the thermodynamic limit $N \rightarrow \infty$ one obtains the final result
\begin{equation}
    \chi_4(t) = 2 \bar{\rho} \gamma^2 \tau_n \left[ t + \tau_n \left( e^{-\frac{t}{\tau_n}} -1\right) \right] e^{-2 \gamma \bar{\rho} t} \ .
\end{equation}

For a classical Ising model, there is a certain freedom in the choice of dynamical rules.  The question is then natural to what degree the results depend on the choice.
We find that the presence of creation/annihilation events is not required, nor is the creation of defects as \emph{pairs}: Purely diffusive fluctuations of monopole density are sufficient to generate signal in $\chi_4$.

The diffusive fluctuations around a globally constant monopole number cause a peak in $\chi_4(t)$ with the same shape Eq.~\eqref{eq:chi4_tl}, see App.~\ref{app:diffusion}.
The recombination time $\tau_n \rightarrow \tau_d = \left( D k_\mathrm{min}^2 \right)^{-1} $ has to be replaced by the characteristic timescale of diffusion $\tau_d$, where $k_\mathrm{min}$ is the magnitude of the smallest non-zero wavevector.
(Numerical prefactor of course differs.)
However, the scaling $\tau_d \sim N^{2/3}$ causes the numerical results to converge slowly in system size, making creation-diffusion-annihilation dynamics the more convenient choice.

The case of globally constant monopole number can alternatively be understood by identifying the absence of creation/annihilation events by taking $\lim_{\tau_n \rightarrow \infty} \chi_4(t)= 2 \bar{\rho} \gamma^2 t^2 e^{-2 \gamma \bar{\rho} t}$.
The latter expression retains the peak in $\chi_4(t)$, see App.~\ref{app:lifetime_dependence}.
Finally, the mean-field description of monopole number fluctuations, Eq.~\eqref{eq:mono_noise}, neglects correlations between a monopole and antimonopole:
It turns out that correlations from pair creation are negligible, as shown in  App.~\ref{app:lifetime_dependence}, in agreement with Ref.~\onlinecite{Toninelli2005}.
Neither do magnetic and entropic interactions lead to notable effects within the accuracy of our results.

\subsection{Rate equation model of monopole number fluctuations}
\label{app:rate_eq}

The monopole density $\rho(\vec{r},t)$ obeys a reaction-diffusion equation
\begin{equation}
    \partial_t \rho = D \partial_x^2 \rho + g - k \rho^2
\end{equation}
with pair creation rate $g$, annihilation rate $k$ and monopole diffusion constant $D$. In a mean field treatment the diffusion term is ignored, and instead absorbed in to an effective reaction constant for the annihilation reaction, $k \rightarrow k_{\mathrm{eff}} = D \cdot \mathcal{O}(1)$. The exact prefactors depend on the geometric details. This equation takes into account that before an annihilation reaction takes place, the two particles need to find each other. Having eliminated spatial dependence, the master equation for the probability $p(m)$ to find $m$ monopole pairs in a system of $V$ sites reads
\begin{equation}
    \begin{split}
        \partial_t p(m,t) &= gV p(m-1,t) + \frac{k_{\mathrm{eff}}}{V} (m+1)^2 p(m+1,t) \\ &- \left( gV + \frac{k_{\mathrm{eff}}}{V} m^2\right) p(m,t) \ .
    \end{split}
    \label{eq:mono_pair_master_eq}
\end{equation}
Here the pair creation rate is $g = \tau_1^{-1}$. Taking the continuum limit of large $m$ while keeping $m/V$ constant, Eq.~\eqref{eq:mono_pair_master_eq} translates to the Langevin equation
\begin{equation}
    \partial_t m = gV - \frac{k_{\mathrm{eff}}}{V} m^2 + \sqrt{gV + \frac{k_{\mathrm{eff}}}{V} m^2} \cdot \eta(t)
    \label{eq:mono_pair_langevin}
\end{equation}
with white noise $\left< \eta(t) \eta(t')\right> = \delta(t-t')$. The steady state of the Langevin equation \eqref{eq:mono_pair_langevin} is $\bar{m} = V \sqrt{g/k_{\mathrm{eff}}} \sim V e^{-2J/T}$. Expanding around the steady state $m = \bar{m} + \delta m$, and keeping only the linear terms in $\delta m$ one finds
\begin{equation}
    \partial_t \delta m = - 2 \sqrt{gk_{\mathrm{eff}}} \cdot \delta m + \sqrt{2gV} \cdot \eta (t)\ ,
    \label{eq:linearized_langevin}
\end{equation}
an Ornstein-Uhlenbeck process. 
As the number of mono\-poles $n=2m$,  Eq.~\eqref{eq:linearized_langevin} yields the correlator Eq.~\eqref{eq:mono_noise}.

\subsection{Equivalence of fluctuations caused by creation/annihilation events and diffusion}
\label{app:diffusion}

In the previous section~\ref{app:theory}, Eq.~\eqref{eq:chi4_tl} was derived from a mean-field description of a pair creation-diffusion-annihilation stochastic process. Alternatively, one can derive Eq.~\eqref{eq:chi4_tl} from field theoretic arguments, which allows the extension to density fluctuations that purely arise from diffusion. Here, we derive that diffusive quasiparticle density fluctuations give the same functional form of $\chi_4(t)$ as fluctuations caused by creation/annihilation dynamics (up to prefactors).

Consider the quasiparticle number is described by a coarse-grained field $n(\vec{r},t) = \bar{n} + \delta n(\vec{r} ,t)$. Its probability distribution is given by the free energy functional
\begin{equation}
    F \left[ \delta n \right] = \frac{1}{2 \sigma^2} \int \mathrm{d}^d r \left( \delta n \right)^2 \ .
    \label{eq:gaussian_pdf_deltan}
\end{equation}
The prefactor is chosen in order to reproduce the correct equilibrium distribution. In a non-interacting approximation the occupation number of each site is a Poisson distribution, therefore we require variance to be equal to the mean $\left< \left| \delta n (\vec{k}) \right|^2 \right> = \sigma^2 = \bar{n}$. We neglect the hard--core exclusion of monopoles, because at low densities that we consider here, doubly occupied sites are statistically irrelevant. Creation/annihilation dynamics is modelled by the following evolution equation
\begin{equation}
    \partial_t \delta n (\vec{r},t) = -\frac{1}{\tau_n} \cdot \delta n(\vec{r},t) \ ,
\end{equation}
which corresponds to model A dynamics in the Hohenberg-Halperin classification \cite{HohenbergHalperin1977}. The time dependent two-point correlation function is then
\begin{equation}
    C_{\delta n}( \vec{r} ,t) \equiv \left< \delta n (\vec{r},t) \delta n (\vec{0}, 0) \right> = \sigma^2 e^{- t / \tau_n} \delta(\vec{r} ) \ ,
    \label{eq:correlator_creation}
\end{equation}
which is equal to the result, Eq.~\eqref{eq:mono_noise}, from the mean-field treatment of the creation-diffusion-annihilation process (App.~\ref{app:rate_eq}). The spatial dependence is a Dirac $\delta$ consistent with the physical picture: for the Gaussian probability distribution with free energy according to Eq.~\eqref{eq:gaussian_pdf_deltan}, we need to coarse grain such that every coarse grained window contains a large number of monopoles. Therefore, these windows have linear size much larger than the average monopole spacing. As the latter is the lengthscale that controls pair annihilation, one expects to find no correlations beyond this lengthscale. Eq.~\eqref{eq:correlator_creation} allows to compute $\chi_4$:
\begin{equation}
    \frac{\chi_4(t)}{N} = e^{-2\gamma \bar{\rho} t} \int_N \mathrm{d}^3 r \; e^{\mathrm{Var}  \, \Gamma(\vec{r},t)} \left( e^{\mathrm{Var} \, \Gamma(\vec{r},t)} - 1 \right) \ ,
\end{equation}
where the spatial integration is normalized such that $\int_N \mathrm{d}^3 r = N$, and
\begin{equation}
    \mathrm{Var} \, \Gamma(\vec{r},t) = \frac{\gamma^2}{N^2} \cdot 2 \int_0^t \mathrm{d}\tau \, (t-\tau) C_{\delta n}(\vec{r},t) \ .
    \label{eq:vargamma_spatial}
\end{equation}
As $\sigma^2/N = \bar{\rho}$ is  intensive, the variance scales as $\mathrm{Var} \, \Gamma(\vec{r},t) \sim N^{-1}$. Therefore it is justified to expand the integrand as: $e^x (e^x -1) = x + \mathcal{O}(x^2)$, so that 
\begin{equation}
    \chi_4(t) = e^{-2\gamma \bar{\rho} t} \cdot 2 \gamma^2 \bar{\rho} \int_0^t \mathrm{d}\tau \, (t-\tau) e^{- \tau / \tau_n} \int_N \mathrm{d}^3 r \,\delta(\vec{r} ) \ .
\end{equation}
This yields the result Eq.~\eqref{eq:chi4_tl}. Second order corrections from the expansion of the integrand are $\mathcal{O}(N^{-1})$.

This computation can be straightforwardly generalised to the case of conserved quasiparticle number. Model B dynamics then gives
\begin{equation}
    \partial_t \delta n (\vec{r},t) = D \nabla^2 \delta n(\vec{r},t) \ ,
\end{equation}
and the two-point correlation function in a finite threedimensional system can be approximated
\begin{equation}
    C_{\delta n}( \vec{r} ,t) \sim \sigma^2 e^{- t / \tau_d} \frac{e^{-r^2 / 4(Dt + a^2)}}{\left( 4 \pi (D t + a^2) \right)^{3/2}} \ ,
    \label{eq:correlator_diffusion}
\end{equation}
where $\tau_d^{-1} = D k_\mathrm{min}^2$ is the timescale imposed by the smallest non-zero wavevector in a finite size system. $a$ denotes the linear size of a coarse-graining window such that the monopole number within a coarse-grained window is large enough to justify the assumption that the probability distribution of fluctuations is Gaussian with free energy  Eq.~\eqref{eq:gaussian_pdf_deltan}. Redoing the calculation presented above for the case of creation/annihilation dynamics while taking the large $N$ limit $\int_N \mathrm{d}^3 r e^{-r^2 / 4Dt} \left( 4 \pi D t \right)^{-3/2}  \rightarrow 1$, one again (up to prefactors) arrives at Eq.~\eqref{eq:chi4_tl}, but with $\tau_n$ replaced by $\tau_d$. This theory is valid in a parameter range that respects the hierarchy of timescales $a^2/D \ll (\gamma \bar{\rho})^{-1} \ll \tau_d$. The regime of interest in spin ice lies at monopole densities of the order $\bar{\rho} \sim 10^{-3}$. However, in this regime the slow growth of $\tau_d \sim N^{2/3}$ prevents meaningful numerical simulations on computationally accessible system sizes. To summarise, the peak in $\chi_4$ is caused by density fluctuations of quasiparticles whose motion mediates spin relaxation, and it can be described by Eq.~\eqref{eq:chi4_tl}, regardless of whether overall quasiparticle number is conserved.

\subsection{Dependence of $\chi_4^*$ on quasiparticle lifetime}
\label{app:lifetime_dependence}

\begin{figure}
	\centering
	\includegraphics[width=\linewidth]{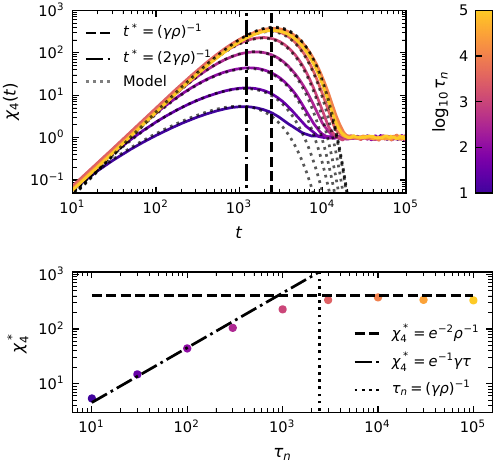}
	\caption{Dependence of $\chi_4$ on quasiparticle lifetime $\tau_n$. \textbf{Upper panel:} $\chi_4(t)$ shown for different values of $\tau_n$. The analytical model Eq.~\eqref{eq:chi4_tl} correctly captures the lifetime dependence. The peak time $t^*$ drifts by a factor of 2 when increasing $\tau_n$. The parameter $\gamma$ is determined as described in App.~\ref{app:numerics}. \textbf{Lower panel:} In the regime $\tau_n \gg (\gamma \bar{\rho})^{-1}$ the peak height is given by the inverse particle density, in the opposite regime it signals the particle lifetime.}
	\label{fig:app_lifetime}
\end{figure}

We analyse the simplest and most abstract model as possible of spin relaxation via defect diffusion, analogous to the model analysed in \cite{Toninelli2005}. Contrary to spin ice, this allows the quasiparticle lifetime $\tau_n$ and the magnetic relaxation time to be tuned independently. After explaining the model, we  discuss the influence of $\tau_n$ on $\chi_4^*$.

Ising spins are placed on the links of a simple cubic lattice in three dimensions.
Particles live on the vertices of the lattice.
A lattice with $N$ spins has $N/3$ vertices.
Two parameters can be chosen independently: the mean density of particles $\bar{\rho}$ and their lifetime $\tau_n$.
A timestep consists of the following steps:
First, a random number $k = \operatorname{Poisson}(N \bar{\rho} / \tau_n)$ of particles is created on random vertices.
At the moment of creation every particle is assigned its lifetime $\tau_L$, drawn from the distribution $P(\tau_L) = \tau_n^{-1} e^{-\tau_L / \tau_n}$.
Then, every particle performs one hop in a random direction, where the spin residing on the traversed bond is flipped.
Particles are non-interacting, they can occupy the same vertex. 
Particles that have reached their lifetime are removed.

Fig.~\ref{fig:app_lifetime} shows the results. $\chi_4(t)$ follows the lineshape predicted by Eq.~\eqref{eq:chi4_tl}.
This shows that the magnetic and entropic interactions between magnetic monopoles in spin ice, and their correlations induced from them being created in pairs, are negligible on the level of accuracy that we probe: the abstract model analysed here contains none of these features, while keeping the relevant statistics the same as in spin ice, namely the magnetic relaxation time is given by the inverse particle density, the particle number follows Poissonian statistics and its time dependence is the Ornstein-Uhlenbeck process.

One can separate two asymptotic regimes. First, when  particle lifetime is much larger than spin relaxation time, $\tau_n \gg (\gamma \bar{\rho})^{-1}$.
Then, Eq.~\ref{eq:chi4_tl} simplifies to $\lim_{\tau_n \rightarrow \infty} \chi_4(t) =  \bar{\rho} \gamma^2 t^2 e^{-2 \gamma \bar{\rho} t}$.
The maximum can be found analytically to be $\chi_4^* = e^{-2} \bar{\rho}^{-1}$, and is reached at time $t^* = (\gamma \bar{\rho})^{-1}$.
Conversely, for $\tau_n \ll (\gamma \bar{\rho})^{-1}$, Eq.~\eqref{eq:chi4_tl} yields $\lim_{\tau_n \rightarrow 0} \chi_4(t) =  2 \bar{\rho} \gamma^2 \tau_n t e^{-2 \gamma \bar{\rho} t}$. Maximizing one obtains $t^* = (2 \gamma \bar{\rho})^{-1}$ and $\chi_4^* = e^{-1} \gamma \tau_n$.
$t^*$ is still of the order of the magnetic relaxation time, but the correlation volume now scales with the lifetime: A single particle can only rearrange on average $\gamma \tau_n$ spins before it perishes.

\section{Validity of bSM dynamics}
\label{app:bsm_validity}

\begin{figure*}
    \centering
    \includegraphics[width=\textwidth]{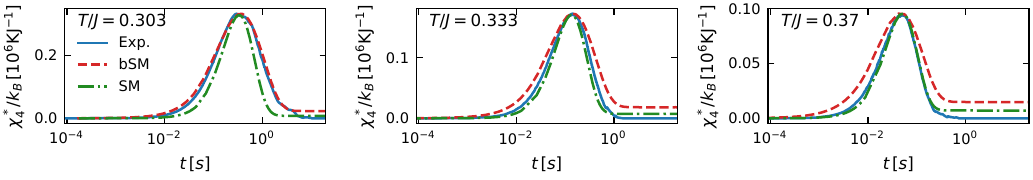}
    \caption{$\chi_4$ as function of time for different temperatures. Each panel shows the experimental data, the numerical data with bSM dynamics as well as the numerical data with SM dynamics. The numerical data was rescaled in both axes to match the peak of the experimental data. The scaling factors are not equal across the panels. The temperature for comparison was chosen in order to approximately match the monopole density. The experimental data (from \cite{Dasini2026}) displayed was taken at the following temperatures: $0.621 \, \mathrm{K}$, $0.661 \, \mathrm{K}$ and $0.722 \, \mathrm{K}$ (from left to right).}
    \label{fig:bsm_validity}
\end{figure*}

As it was shown in Ref.~\cite{Hallen2022}, the nearest-neighbour spin ice model with bSM dynamics captures the dynamics in experiments especially well in the regime of temperatures  $T \lesssim 1.0 \, \mathrm{K}$.
The agreement is best for the lowest reachable temperatures, right before $\mathrm{Dy_2 Ti_2 O_7}$ spin ice falls out of equilibrium in experiments~\cite{Dasini2026}, which happens around $T \approx0.6 \, \mathrm{K}$.
In order to compare numerical and experimental data, the temperature is chosen such that both data sets correspond to approximately equal monopole densities. 
For the numerical data, monopole density can be directly read of from the results.
The monopole density for a given temperature in $\mathrm{K}$ was computed as described in Ref.~\onlinecite{Castelnovo2011}.

In the main text (Fig.~\ref{fig:mechanism_experiment}~\textbf{c}) our numerical results are compared to experimental data taken at $T=0.60 \, \mathrm{K}$.
In this case, the time is rescaled by the known microscopic spin flip time $\tau_0 = 85 \mathrm{\mu s}$ \cite{Hallen2022}, and the peak height is rescaled to match the experimental data.
Fig.~\ref{app:bsm_validity} shows the comparison at higher temperatures. 
In the latter cases, rescaling along both $\chi_4$- as well as time-axes was applied in order to match peak height and position.
The overall agreement is still very good, but the timescale does not match quantitatively.
In addition, also the SM dynamics seem to reproduce the experiment reasonably well.

\section{Large time plateau of $\chi_4$}
\label{app:plateau}

In the infinite time limit consider
\begin{equation}
    \begin{split}
        N \chi_4(t) &= \sum_{i,j=1}^N \left< S_i(t) S_j(t ) S_i(0) S_j(0) \right> \\ &\qquad \qquad
        -  \left< \sum_{i=1}^N S_i(t) S_i(0) \right>^2 \ .
        \label{eq:chi4_plateau}
    \end{split}
\end{equation}
The 4-spin expectation value factors for large times, because the spins decorrelate: $\lim_{t\rightarrow \infty} \left< S_i(t) S_j(t ) S_i(0) S_j(0) \right> = \left<  S_i(0) S_j(0) \right>^2 $.
In the case of spin ice, the local constraints ("ice-rule") induce algebraically decaying correlations between the spins: $\left< S_i S_j \right> \sim |i-j|^{-3}$, while the spin autocorrelation $\lim_{t\rightarrow \infty} \left< S_i(t) S_i(0) \right> = 0$.
The double sum over $\left<  S_i(0) S_j(0) \right>^2$ can be performed exactly on the Bethe lattice of tetrahedra and yields $\chi_4(t \rightarrow \infty) = 2$, which is indeed the plateau value observed in the numerical results (see fig. \ref{fig:mechanism_experiment}~\textbf{b}).
This is not captured in the coarse-grained model, as that model does not contain the microscopic details that cause the static spin correlations. In that model, $\chi_4$ decays exponentially to zero, with a decay rate given by twice the decay rate of $\left< C(t) \right>$. 

For para- and ferromagnets, the spin correlation function can be written as
\begin{equation}
    \left< S_i(0) S_j(0) \right> = (1 - m^2) e^{-\left|\vec{r}_i - \vec{r}_j \right| / \xi} + m^2 \ ,
    \label{eq:sisj_ferromagnet}
\end{equation}
with correlation length $\xi$, and average magnetization per spin $\left< S_i\right> = m$.
Factorising the expectation values in Eq.~\eqref{eq:chi4_plateau} as described above, and plugging in Eq.\eqref{eq:sisj_ferromagnet}, one obtains
\begin{equation}
    \begin{split}
        N \lim_{t \rightarrow \infty} \chi_4(t) = &\sum_{i,j=1}^N \left[ (1-m^2)^2 e^{-2\left|\vec{r}_i - \vec{r}_j \right| / \xi} \right. \\ &\qquad + \left. 2m^2(1-m^2) e^{-\left|\vec{r}_i - \vec{r}_j \right| / \xi}\right]
    \end{split}
\end{equation}
In the parameter regime $N \gg \xi^3 \gg 1$ (note that this does not hold close to the critical point, where $\xi$ diverges) the double sums can be evaluated using a continuum approximation, which gives the result
\begin{equation}
    \lim_{t \rightarrow \infty} \chi_4(t) = \pi \xi^3 \left( 1 + 14m^2 - 15m^4\right) \ .
\end{equation}
The plateau height of a paramagnet is therefore given by the correlation length. In the ferromagnetic phase, the finite expectation value of the magnetization also enters.
The same derivation holds for states with antiferromagnetic long-range order, because all staggering prefactors occur squared. One only has to replace $m$ by the staggered magnetization $m_s$. 

\section{Ising Lattice Gauge Theory}
\label{app:lgt}

The Hamiltonian of Wegner's 3D Ising lattice gauge theory~\cite{Wegner1971} is given by
\begin{equation}
    \mathcal{H} = -J \sum_p U_p = -J \sum_p \prod_{i \in \partial p} S_i \ ,
\end{equation}
where Ising degrees of freedom, $S_i = \pm 1$, are placed on the links of a simple cubic lattice, and their interaction ($J>0$) is the product of the the four $S_i$ on the perimeter $\partial p$ of a given square plaquette $p$.
The spin autocorrelation, Eq.~\eqref{eq:spin_autocorrelation}, is not invariant under gauge transformations.
The minimal gauge invariant quantity is the plaquette operator $U_p$, and therefore in this model we consider $C_u(t) = \frac{1}{N_p} \sum_p U_p(t) U_p(0)$ (with $N_p$ the number of plaquettes).
$\chi_4$ is then constructed in analogy to Eq.~\eqref{eq:chi4def}: $\chi_4 = N_p \operatorname{Var}C_u(t)$.

The nature of flux excitation is as follows: In the ground state, all plaquettes fulfill $U_p=1$, and a single spin flip creates $4$ frustrated plaquettes $U_p=-1$.
To every frustrated plaquette, one assigns a microscopic flux line segment piercing perpendicularly through it.
These flux lines form closed loops.
The confinement transition can be interpreted as a loss of tension of the flux loops: below $T_c$ flux loops are small with a typical linear size $l(T)$ (hence we refer to it as confined phase), and above $T_c$ the flux loops percolate~\cite{Agrawal2025}, i.e.\ are deconfined.
Note that the phases would be interchanged if one considered (dynamics of) charges instead of fluxes.

\subsection{Lengthscale of flux confinement}
\label{app:ell}
The lengthscale of flux confinement is computed as follows.
We extract the typical size $l(T)$ from the scaling of the Wegner-Wilson loop operator $W(C)$, which,
for a rectangular contour $C$ with sidelengths $L_1$ and $L_2$, is defined as
\begin{equation}
    W(C) = \prod_{i \in C} S_i = \prod_{p \in \operatorname{int}(C)} U_p \ .
    \label{eq:wilson_loops}
\end{equation}
As evident from this equation, $W(C)$ gives the parity of the number of frustrated plaquettes encircled by $C$.
For large contours $C$, confined flux loops will have a typical lengthscale $l \ll L_i$.
Therefore, flux loops far away from $C$  contribute negligibly.
The dominant contribution  comes from flux loops close to the contour $C$, which link with $C$.
This leads to the perimeter law~\cite{Kogut1979}
\begin{equation}
    \left< W (C) \right> = e^{-\alpha l P \; + \; \mathrm{other\;contributions}} \ ,
\end{equation}
where $P=2(L_1 + L_2)$ is the perimeter of the contour $C$.
$L_i$ and $l$ count the number of links of the lattice, i.e.\ they are dimensionless.
The coefficient $\alpha$ is assumed to be independent of temperature, as the latter only controls the density of flux excitations,  reflected in the lengthscale $l$.
As our primary goal is to investigate the scaling of the lengthscale of flux confinement with $\chi_4^*$, we can absorb the multiplicative constant $\alpha$ and define the effective confinement length $\ell(T) \equiv \alpha l(T)$.

In our numerics,
$\left< W (C) \right>$ is computed using standard Monte Carlo sampling for lattices with $N_p=3\cdot60^3$ plaquettes.
Then, $\ell$ can be extracted by comparing the expectation values of $2$ loops with different perimeter:
\begin{equation}
    \ell = \frac{-1}{P_1 - P_2} \log \frac{\left< W (C_1) \right>}{\left< W (C_2) \right>} \ .
\end{equation}
This is done for every possible combination of loops (using only loops with area $L_1 L_2 > 40$ to avoid area-law contributions for small loops), yielding a histogram of $\ell$.
For every histogram, the mean $\bar{\ell}_i$ as well as the standard deviation $\sigma_{\ell_i}$ are computed.
The values plotted in the main Fig.~\ref{fig:fm_and_lgt}~\textbf{b}
5 are the weighted mean values over the so created $\bar{\ell}_i$, whose weight is given by their respective inverse standard deviation $1/\sigma_{\ell_i}$.

\newpage
\bibliography{apssamp}

\begin{thebibliography}{56}%
\makeatletter
\providecommand \@ifxundefined [1]{%
 \@ifx{#1\undefined}
}%
\providecommand \@ifnum [1]{%
 \ifnum #1\expandafter \@firstoftwo
 \else \expandafter \@secondoftwo
 \fi
}%
\providecommand \@ifx [1]{%
 \ifx #1\expandafter \@firstoftwo
 \else \expandafter \@secondoftwo
 \fi
}%
\providecommand \natexlab [1]{#1}%
\providecommand \enquote  [1]{``#1''}%
\providecommand \bibnamefont  [1]{#1}%
\providecommand \bibfnamefont [1]{#1}%
\providecommand \citenamefont [1]{#1}%
\providecommand \href@noop [0]{\@secondoftwo}%
\providecommand \href [0]{\begingroup \@sanitize@url \@href}%
\providecommand \@href[1]{\@@startlink{#1}\@@href}%
\providecommand \@@href[1]{\endgroup#1\@@endlink}%
\providecommand \@sanitize@url [0]{\catcode `\\12\catcode `\$12\catcode
  `\&12\catcode `\#12\catcode `\^12\catcode `\_12\catcode `\%12\relax}%
\providecommand \@@startlink[1]{}%
\providecommand \@@endlink[0]{}%
\providecommand \url  [0]{\begingroup\@sanitize@url \@url }%
\providecommand \@url [1]{\endgroup\@href {#1}{\urlprefix }}%
\providecommand \urlprefix  [0]{URL }%
\providecommand \Eprint [0]{\href }%
\providecommand \doibase [0]{https://doi.org/}%
\providecommand \selectlanguage [0]{\@gobble}%
\providecommand \bibinfo  [0]{\@secondoftwo}%
\providecommand \bibfield  [0]{\@secondoftwo}%
\providecommand \translation [1]{[#1]}%
\providecommand \BibitemOpen [0]{}%
\providecommand \bibitemStop [0]{}%
\providecommand \bibitemNoStop [0]{.\EOS\space}%
\providecommand \EOS [0]{\spacefactor3000\relax}%
\providecommand \BibitemShut  [1]{\csname bibitem#1\endcsname}%
\let\auto@bib@innerbib\@empty
\bibitem [{\citenamefont {Chaikin}\ and\ \citenamefont
  {Lubensky}(1995)}]{Chaikin_Lubensky_1995}%
  \BibitemOpen
  \bibfield  {author} {\bibinfo {author} {\bibfnamefont {P.~M.}\ \bibnamefont
  {Chaikin}}\ and\ \bibinfo {author} {\bibfnamefont {T.~C.}\ \bibnamefont
  {Lubensky}},\ }\href@noop {} {\emph {\bibinfo {title} {Principles of
  Condensed Matter Physics}}}\ (\bibinfo  {publisher} {Cambridge University
  Press},\ \bibinfo {year} {1995})\BibitemShut {NoStop}%
\bibitem [{\citenamefont {Debenedetti}\ and\ \citenamefont
  {Stillinger}(2001)}]{DebenedettiStillinger2001}%
  \BibitemOpen
  \bibfield  {author} {\bibinfo {author} {\bibfnamefont {P.~G.}\ \bibnamefont
  {Debenedetti}}\ and\ \bibinfo {author} {\bibfnamefont {F.~H.}\ \bibnamefont
  {Stillinger}},\ }\bibfield  {title} {\bibinfo {title} {Supercooled liquids
  and the glass transition},\ }\href {https://doi.org/10.1038/35065704}
  {\bibfield  {journal} {\bibinfo  {journal} {Nature}\ }\textbf {\bibinfo
  {volume} {410}},\ \bibinfo {pages} {259} (\bibinfo {year}
  {2001})}\BibitemShut {NoStop}%
\bibitem [{\citenamefont {Kob}\ \emph {et~al.}(1997)\citenamefont {Kob},
  \citenamefont {Donati}, \citenamefont {Plimpton}, \citenamefont {Poole},\
  and\ \citenamefont {Glotzer}}]{Kob1997}%
  \BibitemOpen
  \bibfield  {author} {\bibinfo {author} {\bibfnamefont {W.}~\bibnamefont
  {Kob}}, \bibinfo {author} {\bibfnamefont {C.}~\bibnamefont {Donati}},
  \bibinfo {author} {\bibfnamefont {S.~J.}\ \bibnamefont {Plimpton}}, \bibinfo
  {author} {\bibfnamefont {P.~H.}\ \bibnamefont {Poole}},\ and\ \bibinfo
  {author} {\bibfnamefont {S.~C.}\ \bibnamefont {Glotzer}},\ }\bibfield
  {title} {\bibinfo {title} {Dynamical heterogeneities in a supercooled
  lennard-jones liquid},\ }\href {https://doi.org/10.1103/PhysRevLett.79.2827}
  {\bibfield  {journal} {\bibinfo  {journal} {Phys. Rev. Lett.}\ }\textbf
  {\bibinfo {volume} {79}},\ \bibinfo {pages} {2827} (\bibinfo {year}
  {1997})}\BibitemShut {NoStop}%
\bibitem [{\citenamefont {Cugliandolo}\ and\ \citenamefont
  {Kurchan}(1993)}]{CugliandoloKurchan1993}%
  \BibitemOpen
  \bibfield  {author} {\bibinfo {author} {\bibfnamefont {L.~F.}\ \bibnamefont
  {Cugliandolo}}\ and\ \bibinfo {author} {\bibfnamefont {J.}~\bibnamefont
  {Kurchan}},\ }\bibfield  {title} {\bibinfo {title} {Analytical solution of
  the off-equilibrium dynamics of a long-range spin-glass model},\ }\href
  {https://doi.org/10.1103/PhysRevLett.71.173} {\bibfield  {journal} {\bibinfo
  {journal} {Phys. Rev. Lett.}\ }\textbf {\bibinfo {volume} {71}},\ \bibinfo
  {pages} {173} (\bibinfo {year} {1993})}\BibitemShut {NoStop}%
\bibitem [{\citenamefont {Balents}(2010)}]{Balents2010}%
  \BibitemOpen
  \bibfield  {author} {\bibinfo {author} {\bibfnamefont {L.}~\bibnamefont
  {Balents}},\ }\bibfield  {title} {\bibinfo {title} {Spin liquids in
  frustrated magnets},\ }\href {https://doi.org/10.1038/nature08917} {\bibfield
   {journal} {\bibinfo  {journal} {Nature}\ }\textbf {\bibinfo {volume}
  {464}},\ \bibinfo {pages} {199} (\bibinfo {year} {2010})}\BibitemShut
  {NoStop}%
\bibitem [{\citenamefont {Knolle}\ and\ \citenamefont
  {Moessner}(2019)}]{Knolle2019review}%
  \BibitemOpen
  \bibfield  {author} {\bibinfo {author} {\bibfnamefont {J.}~\bibnamefont
  {Knolle}}\ and\ \bibinfo {author} {\bibfnamefont {R.}~\bibnamefont
  {Moessner}},\ }\bibfield  {title} {\bibinfo {title} {A field guide to spin
  liquids},\ }\href {https://doi.org/10.1146/annurev-conmatphys-031218-013401}
  {\bibfield  {journal} {\bibinfo  {journal} {Annual Review of Condensed Matter
  Physics}\ }\textbf {\bibinfo {volume} {10}},\ \bibinfo {pages} {451–472}
  (\bibinfo {year} {2019})}\BibitemShut {NoStop}%
\bibitem [{\citenamefont {Wen}(2017)}]{Wen2017}%
  \BibitemOpen
  \bibfield  {author} {\bibinfo {author} {\bibfnamefont {X.-G.}\ \bibnamefont
  {Wen}},\ }\bibfield  {title} {\bibinfo {title} {Colloquium: Zoo of
  quantum-topological phases of matter},\ }\href
  {https://doi.org/10.1103/RevModPhys.89.041004} {\bibfield  {journal}
  {\bibinfo  {journal} {Reviews of Modern Physics}\ }\textbf {\bibinfo {volume}
  {89}},\ \bibinfo {pages} {041004} (\bibinfo {year} {2017})}\BibitemShut
  {NoStop}%
\bibitem [{\citenamefont {Moessner}\ and\ \citenamefont
  {Moore}(2021)}]{Moessner_Moore_2021}%
  \BibitemOpen
  \bibfield  {author} {\bibinfo {author} {\bibfnamefont {R.}~\bibnamefont
  {Moessner}}\ and\ \bibinfo {author} {\bibfnamefont {J.~E.}\ \bibnamefont
  {Moore}},\ }\href@noop {} {\emph {\bibinfo {title} {Topological Phases of
  Matter}}}\ (\bibinfo  {publisher} {Cambridge University Press},\ \bibinfo
  {year} {2021})\BibitemShut {NoStop}%
\bibitem [{\citenamefont {Toninelli}\ \emph {et~al.}(2005)\citenamefont
  {Toninelli}, \citenamefont {Wyart}, \citenamefont {Berthier}, \citenamefont
  {Biroli},\ and\ \citenamefont {Bouchaud}}]{Toninelli2005}%
  \BibitemOpen
  \bibfield  {author} {\bibinfo {author} {\bibfnamefont {C.}~\bibnamefont
  {Toninelli}}, \bibinfo {author} {\bibfnamefont {M.}~\bibnamefont {Wyart}},
  \bibinfo {author} {\bibfnamefont {L.}~\bibnamefont {Berthier}}, \bibinfo
  {author} {\bibfnamefont {G.}~\bibnamefont {Biroli}},\ and\ \bibinfo {author}
  {\bibfnamefont {J.-P.}\ \bibnamefont {Bouchaud}},\ }\bibfield  {title}
  {\bibinfo {title} {Dynamical susceptibility of glass formers: Contrasting the
  predictions of theoretical scenarios},\ }\href
  {https://doi.org/10.1103/PhysRevE.71.041505} {\bibfield  {journal} {\bibinfo
  {journal} {Phys. Rev. E}\ }\textbf {\bibinfo {volume} {71}},\ \bibinfo
  {pages} {041505} (\bibinfo {year} {2005})}\BibitemShut {NoStop}%
\bibitem [{\citenamefont {Berthier}\ and\ \citenamefont
  {Biroli}(2011)}]{BerthierBiroli2011}%
  \BibitemOpen
  \bibfield  {author} {\bibinfo {author} {\bibfnamefont {L.}~\bibnamefont
  {Berthier}}\ and\ \bibinfo {author} {\bibfnamefont {G.}~\bibnamefont
  {Biroli}},\ }\bibfield  {title} {\bibinfo {title} {Theoretical perspective on
  the glass transition and amorphous materials},\ }\href
  {https://doi.org/10.1103/RevModPhys.83.587} {\bibfield  {journal} {\bibinfo
  {journal} {Rev. Mod. Phys.}\ }\textbf {\bibinfo {volume} {83}},\ \bibinfo
  {pages} {587} (\bibinfo {year} {2011})}\BibitemShut {NoStop}%
\bibitem [{\citenamefont {Ritort}\ and\ \citenamefont
  {Sollich}(2003)}]{RitortSollich2003}%
  \BibitemOpen
  \bibfield  {author} {\bibinfo {author} {\bibfnamefont {F.}~\bibnamefont
  {Ritort}}\ and\ \bibinfo {author} {\bibfnamefont {P.}~\bibnamefont
  {Sollich}},\ }\bibfield  {title} {\bibinfo {title} {Glassy dynamics of
  kinetically constrained models},\ }\href
  {https://doi.org/10.1080/0001873031000093582} {\bibfield  {journal} {\bibinfo
   {journal} {Advances in Physics}\ }\textbf {\bibinfo {volume} {52}},\
  \bibinfo {pages} {219} (\bibinfo {year} {2003})}\BibitemShut {NoStop}%
\bibitem [{\citenamefont {Garrahan}\ and\ \citenamefont
  {Chandler}(2002)}]{Garrahan2002}%
  \BibitemOpen
  \bibfield  {author} {\bibinfo {author} {\bibfnamefont {J.~P.}\ \bibnamefont
  {Garrahan}}\ and\ \bibinfo {author} {\bibfnamefont {D.}~\bibnamefont
  {Chandler}},\ }\bibfield  {title} {\bibinfo {title} {Geometrical explanation
  and scaling of dynamical heterogeneities in glass forming systems},\ }\href
  {https://doi.org/10.1103/PhysRevLett.89.035704} {\bibfield  {journal}
  {\bibinfo  {journal} {Phys. Rev. Lett.}\ }\textbf {\bibinfo {volume} {89}},\
  \bibinfo {pages} {035704} (\bibinfo {year} {2002})}\BibitemShut {NoStop}%
\bibitem [{\citenamefont {Gresista}\ \emph {et~al.}(2026)\citenamefont
  {Gresista}, \citenamefont {Lozano-G\'omez}, \citenamefont {Vojta},
  \citenamefont {Trebst},\ and\ \citenamefont
  {Iqbal}}]{gresista2026quantumcoulombliquids}%
  \BibitemOpen
  \bibfield  {author} {\bibinfo {author} {\bibfnamefont {L.}~\bibnamefont
  {Gresista}}, \bibinfo {author} {\bibfnamefont {D.}~\bibnamefont
  {Lozano-G\'omez}}, \bibinfo {author} {\bibfnamefont {M.}~\bibnamefont
  {Vojta}}, \bibinfo {author} {\bibfnamefont {S.}~\bibnamefont {Trebst}},\ and\
  \bibinfo {author} {\bibfnamefont {Y.}~\bibnamefont {Iqbal}},\ }\bibfield
  {title} {\bibinfo {title} {Quantum coulomb liquids of different rank in the
  breathing pyrochlore antiferromagnet},\ }\href
  {https://doi.org/10.1103/87fn-g2j3} {\bibfield  {journal} {\bibinfo
  {journal} {Phys. Rev. Lett.}\ }\textbf {\bibinfo {volume} {137}},\ \bibinfo
  {pages} {066504} (\bibinfo {year} {2026})}\BibitemShut {NoStop}%
\bibitem [{\citenamefont {Meinel}\ \emph {et~al.}(2022)\citenamefont {Meinel},
  \citenamefont {Vorobyov}, \citenamefont {Wang}, \citenamefont {Yavkin},
  \citenamefont {Pfender}, \citenamefont {Sumiya}, \citenamefont {Onoda},
  \citenamefont {Isoya}, \citenamefont {Liu},\ and\ \citenamefont
  {Wrachtrup}}]{Meinel2022}%
  \BibitemOpen
  \bibfield  {author} {\bibinfo {author} {\bibfnamefont {J.}~\bibnamefont
  {Meinel}}, \bibinfo {author} {\bibfnamefont {V.}~\bibnamefont {Vorobyov}},
  \bibinfo {author} {\bibfnamefont {P.}~\bibnamefont {Wang}}, \bibinfo {author}
  {\bibfnamefont {B.}~\bibnamefont {Yavkin}}, \bibinfo {author} {\bibfnamefont
  {M.}~\bibnamefont {Pfender}}, \bibinfo {author} {\bibfnamefont
  {H.}~\bibnamefont {Sumiya}}, \bibinfo {author} {\bibfnamefont
  {S.}~\bibnamefont {Onoda}}, \bibinfo {author} {\bibfnamefont
  {J.}~\bibnamefont {Isoya}}, \bibinfo {author} {\bibfnamefont {R.-B.}\
  \bibnamefont {Liu}},\ and\ \bibinfo {author} {\bibfnamefont {J.}~\bibnamefont
  {Wrachtrup}},\ }\bibfield  {title} {\bibinfo {title} {Quantum nonlinear
  spectroscopy of single nuclear spins},\ }\href
  {https://doi.org/10.1038/s41467-022-32610-8} {\bibfield  {journal} {\bibinfo
  {journal} {Nature Communications}\ }\textbf {\bibinfo {volume} {13}},\
  \bibinfo {pages} {5318} (\bibinfo {year} {2022})}\BibitemShut {NoStop}%
\bibitem [{\citenamefont {Lu}\ \emph {et~al.}(2017)\citenamefont {Lu},
  \citenamefont {Li}, \citenamefont {Hwang}, \citenamefont {Ofori-Okai},
  \citenamefont {Kurihara}, \citenamefont {Suemoto},\ and\ \citenamefont
  {Nelson}}]{Lu2017}%
  \BibitemOpen
  \bibfield  {author} {\bibinfo {author} {\bibfnamefont {J.}~\bibnamefont
  {Lu}}, \bibinfo {author} {\bibfnamefont {X.}~\bibnamefont {Li}}, \bibinfo
  {author} {\bibfnamefont {H.~Y.}\ \bibnamefont {Hwang}}, \bibinfo {author}
  {\bibfnamefont {B.~K.}\ \bibnamefont {Ofori-Okai}}, \bibinfo {author}
  {\bibfnamefont {T.}~\bibnamefont {Kurihara}}, \bibinfo {author}
  {\bibfnamefont {T.}~\bibnamefont {Suemoto}},\ and\ \bibinfo {author}
  {\bibfnamefont {K.~A.}\ \bibnamefont {Nelson}},\ }\bibfield  {title}
  {\bibinfo {title} {Coherent two-dimensional terahertz magnetic resonance
  spectroscopy of collective spin waves},\ }\href
  {https://doi.org/10.1103/PhysRevLett.118.207204} {\bibfield  {journal}
  {\bibinfo  {journal} {Physical Review Letters}\ }\textbf {\bibinfo {volume}
  {118}},\ \bibinfo {pages} {207204} (\bibinfo {year} {2017})}\BibitemShut
  {NoStop}%
\bibitem [{\citenamefont {Gross}\ and\ \citenamefont
  {Bloch}(2017)}]{GrossBloch2017}%
  \BibitemOpen
  \bibfield  {author} {\bibinfo {author} {\bibfnamefont {C.}~\bibnamefont
  {Gross}}\ and\ \bibinfo {author} {\bibfnamefont {I.}~\bibnamefont {Bloch}},\
  }\bibfield  {title} {\bibinfo {title} {Quantum simulations with ultracold
  atoms in optical lattices},\ }\href {https://doi.org/10.1126/science.aal3837}
  {\bibfield  {journal} {\bibinfo  {journal} {Science}\ }\textbf {\bibinfo
  {volume} {357}},\ \bibinfo {pages} {995} (\bibinfo {year}
  {2017})}\BibitemShut {NoStop}%
\bibitem [{\citenamefont {AI}\ and\ \citenamefont
  {{Collaborators}}(2025)}]{GoogleQuantum2025}%
  \BibitemOpen
  \bibfield  {author} {\bibinfo {author} {\bibfnamefont {G.~Q.}\ \bibnamefont
  {AI}}\ and\ \bibinfo {author} {\bibnamefont {{Collaborators}}},\ }\bibfield
  {title} {\bibinfo {title} {Observation of constructive interference at the
  edge of quantum ergodicity},\ }\href
  {https://doi.org/10.1038/s41586-025-09526-6} {\bibfield  {journal} {\bibinfo
  {journal} {Nature}\ }\textbf {\bibinfo {volume} {646}},\ \bibinfo {pages}
  {825} (\bibinfo {year} {2025})}\BibitemShut {NoStop}%
\bibitem [{\citenamefont {Dasini}\ \emph {et~al.}(2026)\citenamefont {Dasini},
  \citenamefont {Carroll}, \citenamefont {Murphy}, \citenamefont {Dawson},
  \citenamefont {Takahashi}, \citenamefont {Sharma}, \citenamefont
  {Jerzembeck}, \citenamefont {Blundell}, \citenamefont {Luke}, \citenamefont
  {Davis},\ and\ \citenamefont {Ward}}]{Dasini2026}%
  \BibitemOpen
  \bibfield  {author} {\bibinfo {author} {\bibfnamefont {J.}~\bibnamefont
  {Dasini}}, \bibinfo {author} {\bibfnamefont {C.}~\bibnamefont {Carroll}},
  \bibinfo {author} {\bibfnamefont {J.}~\bibnamefont {Murphy}}, \bibinfo
  {author} {\bibfnamefont {C.}~\bibnamefont {Dawson}}, \bibinfo {author}
  {\bibfnamefont {H.}~\bibnamefont {Takahashi}}, \bibinfo {author}
  {\bibfnamefont {S.}~\bibnamefont {Sharma}}, \bibinfo {author} {\bibfnamefont
  {F.}~\bibnamefont {Jerzembeck}}, \bibinfo {author} {\bibfnamefont {S.~J.}\
  \bibnamefont {Blundell}}, \bibinfo {author} {\bibfnamefont {G.~M.}\
  \bibnamefont {Luke}}, \bibinfo {author} {\bibfnamefont {J.~C.~S.}\
  \bibnamefont {Davis}},\ and\ \bibinfo {author} {\bibfnamefont
  {J.}~\bibnamefont {Ward}},\ }\bibfield  {title} {\bibinfo {title} {Discovery
  of dynamical heterogeneity in a supercooled magnetic monopole fluid},\ }\href
  {https://doi.org/10.1073/pnas.2528457123} {\bibfield  {journal} {\bibinfo
  {journal} {Proceedings of the National Academy of Sciences}\ }\textbf
  {\bibinfo {volume} {123}},\ \bibinfo {pages} {e2528457123} (\bibinfo {year}
  {2026})},\ \Eprint
  {https://arxiv.org/abs/https://www.pnas.org/doi/pdf/10.1073/pnas.2528457123}
  {https://www.pnas.org/doi/pdf/10.1073/pnas.2528457123} \BibitemShut {NoStop}%
\bibitem [{\citenamefont {Ryzhkin}(2005)}]{Ryzhkin2005}%
  \BibitemOpen
  \bibfield  {author} {\bibinfo {author} {\bibfnamefont {I.~A.}\ \bibnamefont
  {Ryzhkin}},\ }\bibfield  {title} {\bibinfo {title} {Magnetic relaxation in
  rare-earth oxide pyrochlores},\ }\href {https://doi.org/10.1134/1.2103216}
  {\bibfield  {journal} {\bibinfo  {journal} {Journal of Experimental and
  Theoretical Physics}\ }\textbf {\bibinfo {volume} {101}},\ \bibinfo {pages}
  {481–486} (\bibinfo {year} {2005})}\BibitemShut {NoStop}%
\bibitem [{\citenamefont {Castelnovo}\ \emph {et~al.}(2008)\citenamefont
  {Castelnovo}, \citenamefont {Moessner},\ and\ \citenamefont
  {Sondhi}}]{castelnovo2008magnetic}%
  \BibitemOpen
  \bibfield  {author} {\bibinfo {author} {\bibfnamefont {C.}~\bibnamefont
  {Castelnovo}}, \bibinfo {author} {\bibfnamefont {R.}~\bibnamefont
  {Moessner}},\ and\ \bibinfo {author} {\bibfnamefont {S.~L.}\ \bibnamefont
  {Sondhi}},\ }\bibfield  {title} {\bibinfo {title} {Magnetic monopoles in spin
  ice},\ }\href {https://doi.org/10.1038/nature06433} {\bibfield  {journal}
  {\bibinfo  {journal} {Nature}\ }\textbf {\bibinfo {volume} {451}},\ \bibinfo
  {pages} {42} (\bibinfo {year} {2008})}\BibitemShut {NoStop}%
\bibitem [{\citenamefont {Jaubert}\ and\ \citenamefont
  {Holdsworth}(2009)}]{Jaubert2009}%
  \BibitemOpen
  \bibfield  {author} {\bibinfo {author} {\bibfnamefont {L.~D.~C.}\
  \bibnamefont {Jaubert}}\ and\ \bibinfo {author} {\bibfnamefont {P.~C.~W.}\
  \bibnamefont {Holdsworth}},\ }\bibfield  {title} {\bibinfo {title} {Signature
  of magnetic monopole and dirac string dynamics in spin ice},\ }\href
  {https://doi.org/10.1038/nphys1227} {\bibfield  {journal} {\bibinfo
  {journal} {Nature Physics}\ }\textbf {\bibinfo {volume} {5}},\ \bibinfo
  {pages} {258} (\bibinfo {year} {2009})}\BibitemShut {NoStop}%
\bibitem [{\citenamefont {Hallén}\ \emph {et~al.}(2022)\citenamefont
  {Hallén}, \citenamefont {Grigera}, \citenamefont {Tennant}, \citenamefont
  {Castelnovo},\ and\ \citenamefont {Moessner}}]{Hallen2022}%
  \BibitemOpen
  \bibfield  {author} {\bibinfo {author} {\bibfnamefont {J.~N.}\ \bibnamefont
  {Hallén}}, \bibinfo {author} {\bibfnamefont {S.~A.}\ \bibnamefont
  {Grigera}}, \bibinfo {author} {\bibfnamefont {D.~A.}\ \bibnamefont
  {Tennant}}, \bibinfo {author} {\bibfnamefont {C.}~\bibnamefont
  {Castelnovo}},\ and\ \bibinfo {author} {\bibfnamefont {R.}~\bibnamefont
  {Moessner}},\ }\bibfield  {title} {\bibinfo {title} {Dynamical fractal and
  anomalous noise in a clean magnetic crystal},\ }\href
  {https://doi.org/10.1126/science.add1644} {\bibfield  {journal} {\bibinfo
  {journal} {Science}\ }\textbf {\bibinfo {volume} {378}},\ \bibinfo {pages}
  {1218} (\bibinfo {year} {2022})},\ \Eprint
  {https://arxiv.org/abs/https://www.science.org/doi/pdf/10.1126/science.add1644}
  {https://www.science.org/doi/pdf/10.1126/science.add1644} \BibitemShut
  {NoStop}%
\bibitem [{\citenamefont {Kassner}\ \emph {et~al.}(2015)\citenamefont
  {Kassner}, \citenamefont {Eyvazov}, \citenamefont {Pichler}, \citenamefont
  {Munsie}, \citenamefont {Dabkowska}, \citenamefont {Luke},\ and\
  \citenamefont {Davis}}]{Kassner2015}%
  \BibitemOpen
  \bibfield  {author} {\bibinfo {author} {\bibfnamefont {E.~R.}\ \bibnamefont
  {Kassner}}, \bibinfo {author} {\bibfnamefont {A.~B.}\ \bibnamefont
  {Eyvazov}}, \bibinfo {author} {\bibfnamefont {B.}~\bibnamefont {Pichler}},
  \bibinfo {author} {\bibfnamefont {T.~J.~S.}\ \bibnamefont {Munsie}}, \bibinfo
  {author} {\bibfnamefont {H.~A.}\ \bibnamefont {Dabkowska}}, \bibinfo {author}
  {\bibfnamefont {G.~M.}\ \bibnamefont {Luke}},\ and\ \bibinfo {author}
  {\bibfnamefont {J.~C.~S.}\ \bibnamefont {Davis}},\ }\bibfield  {title}
  {\bibinfo {title} {Supercooled spin liquid state in the frustrated pyrochlore
  $\mathrm{Dy_2Ti_2O_7}$},\ }\href {https://doi.org/10.1073/pnas.1511006112}
  {\bibfield  {journal} {\bibinfo  {journal} {Proceedings of the National
  Academy of Sciences}\ }\textbf {\bibinfo {volume} {112}},\ \bibinfo {pages}
  {8549} (\bibinfo {year} {2015})},\ \Eprint
  {https://arxiv.org/abs/https://www.pnas.org/doi/pdf/10.1073/pnas.1511006112}
  {https://www.pnas.org/doi/pdf/10.1073/pnas.1511006112} \BibitemShut {NoStop}%
\bibitem [{\citenamefont {Carrasquilla}\ and\ \citenamefont
  {Melko}(2017)}]{carrasquilla2017machine}%
  \BibitemOpen
  \bibfield  {author} {\bibinfo {author} {\bibfnamefont {J.}~\bibnamefont
  {Carrasquilla}}\ and\ \bibinfo {author} {\bibfnamefont {R.~G.}\ \bibnamefont
  {Melko}},\ }\bibfield  {title} {\bibinfo {title} {Machine learning phases of
  matter},\ }\href {https://doi.org/10.1038/nphys4035} {\bibfield  {journal}
  {\bibinfo  {journal} {Nature Physics}\ }\textbf {\bibinfo {volume} {13}},\
  \bibinfo {pages} {431} (\bibinfo {year} {2017})}\BibitemShut {NoStop}%
\bibitem [{\citenamefont {Merchant}\ \emph {et~al.}(2023)\citenamefont
  {Merchant}, \citenamefont {Batzner}, \citenamefont {Schoenholz},
  \citenamefont {Aykol}, \citenamefont {Cheon},\ and\ \citenamefont
  {Cubuk}}]{merchant2023scaling}%
  \BibitemOpen
  \bibfield  {author} {\bibinfo {author} {\bibfnamefont {A.}~\bibnamefont
  {Merchant}}, \bibinfo {author} {\bibfnamefont {S.}~\bibnamefont {Batzner}},
  \bibinfo {author} {\bibfnamefont {S.~S.}\ \bibnamefont {Schoenholz}},
  \bibinfo {author} {\bibfnamefont {M.}~\bibnamefont {Aykol}}, \bibinfo
  {author} {\bibfnamefont {G.}~\bibnamefont {Cheon}},\ and\ \bibinfo {author}
  {\bibfnamefont {E.~D.}\ \bibnamefont {Cubuk}},\ }\bibfield  {title} {\bibinfo
  {title} {Scaling deep learning for materials discovery},\ }\href
  {https://doi.org/10.1038/s41586-023-06735-9} {\bibfield  {journal} {\bibinfo
  {journal} {Nature}\ }\textbf {\bibinfo {volume} {624}},\ \bibinfo {pages}
  {80} (\bibinfo {year} {2023})}\BibitemShut {NoStop}%
\bibitem [{\citenamefont {Szymanski}\ \emph {et~al.}(2023)\citenamefont
  {Szymanski}, \citenamefont {Rendy}, \citenamefont {Fei}, \citenamefont
  {Kumar}, \citenamefont {He}, \citenamefont {Milsted}, \citenamefont
  {McDermott}, \citenamefont {Gallant}, \citenamefont {Cubuk}, \citenamefont
  {Merchant}, \citenamefont {Kim}, \citenamefont {Jain}, \citenamefont {Asta},
  \citenamefont {Persson}, \citenamefont {Dagdelen},\ and\ \citenamefont
  {Ceder}}]{szymanski2023autonomous}%
  \BibitemOpen
  \bibfield  {author} {\bibinfo {author} {\bibfnamefont {N.~J.}\ \bibnamefont
  {Szymanski}}, \bibinfo {author} {\bibfnamefont {B.}~\bibnamefont {Rendy}},
  \bibinfo {author} {\bibfnamefont {Y.}~\bibnamefont {Fei}}, \bibinfo {author}
  {\bibfnamefont {R.~E.}\ \bibnamefont {Kumar}}, \bibinfo {author}
  {\bibfnamefont {T.}~\bibnamefont {He}}, \bibinfo {author} {\bibfnamefont
  {D.}~\bibnamefont {Milsted}}, \bibinfo {author} {\bibfnamefont {M.~J.}\
  \bibnamefont {McDermott}}, \bibinfo {author} {\bibfnamefont {M.}~\bibnamefont
  {Gallant}}, \bibinfo {author} {\bibfnamefont {E.~D.}\ \bibnamefont {Cubuk}},
  \bibinfo {author} {\bibfnamefont {A.}~\bibnamefont {Merchant}}, \bibinfo
  {author} {\bibfnamefont {H.}~\bibnamefont {Kim}}, \bibinfo {author}
  {\bibfnamefont {A.}~\bibnamefont {Jain}}, \bibinfo {author} {\bibfnamefont
  {M.}~\bibnamefont {Asta}}, \bibinfo {author} {\bibfnamefont {K.~A.}\
  \bibnamefont {Persson}}, \bibinfo {author} {\bibfnamefont {J.}~\bibnamefont
  {Dagdelen}},\ and\ \bibinfo {author} {\bibfnamefont {G.}~\bibnamefont
  {Ceder}},\ }\bibfield  {title} {\bibinfo {title} {An autonomous laboratory
  for the accelerated synthesis of novel materials},\ }\href
  {https://doi.org/10.1038/s41586-023-06734-w} {\bibfield  {journal} {\bibinfo
  {journal} {Nature}\ }\textbf {\bibinfo {volume} {624}},\ \bibinfo {pages}
  {86} (\bibinfo {year} {2023})}\BibitemShut {NoStop}%
\bibitem [{\citenamefont {Castelnovo}\ \emph {et~al.}(2011)\citenamefont
  {Castelnovo}, \citenamefont {Moessner},\ and\ \citenamefont
  {Sondhi}}]{Castelnovo2011}%
  \BibitemOpen
  \bibfield  {author} {\bibinfo {author} {\bibfnamefont {C.}~\bibnamefont
  {Castelnovo}}, \bibinfo {author} {\bibfnamefont {R.}~\bibnamefont
  {Moessner}},\ and\ \bibinfo {author} {\bibfnamefont {S.~L.}\ \bibnamefont
  {Sondhi}},\ }\bibfield  {title} {\bibinfo {title} {Debye-h\"uckel theory for
  spin ice at low temperature},\ }\href
  {https://doi.org/10.1103/PhysRevB.84.144435} {\bibfield  {journal} {\bibinfo
  {journal} {Phys. Rev. B}\ }\textbf {\bibinfo {volume} {84}},\ \bibinfo
  {pages} {144435} (\bibinfo {year} {2011})}\BibitemShut {NoStop}%
\bibitem [{\citenamefont {Donati}\ \emph {et~al.}(2002)\citenamefont {Donati},
  \citenamefont {Franz}, \citenamefont {Glotzer},\ and\ \citenamefont
  {Parisi}}]{DONATI2002215}%
  \BibitemOpen
  \bibfield  {author} {\bibinfo {author} {\bibfnamefont {C.}~\bibnamefont
  {Donati}}, \bibinfo {author} {\bibfnamefont {S.}~\bibnamefont {Franz}},
  \bibinfo {author} {\bibfnamefont {S.~C.}\ \bibnamefont {Glotzer}},\ and\
  \bibinfo {author} {\bibfnamefont {G.}~\bibnamefont {Parisi}},\ }\bibfield
  {title} {\bibinfo {title} {Theory of non-linear susceptibility and
  correlation length in glasses and liquids},\ }\href
  {https://doi.org/https://doi.org/10.1016/S0022-3093(02)01461-8} {\bibfield
  {journal} {\bibinfo  {journal} {Journal of Non-Crystalline Solids}\ }\textbf
  {\bibinfo {volume} {307-310}},\ \bibinfo {pages} {215} (\bibinfo {year}
  {2002})}\BibitemShut {NoStop}%
\bibitem [{\citenamefont {Anderson}(1956)}]{Anderson1956}%
  \BibitemOpen
  \bibfield  {author} {\bibinfo {author} {\bibfnamefont {P.~W.}\ \bibnamefont
  {Anderson}},\ }\bibfield  {title} {\bibinfo {title} {Ordering and
  antiferromagnetism in ferrites},\ }\href
  {https://doi.org/10.1103/PhysRev.102.1008} {\bibfield  {journal} {\bibinfo
  {journal} {Phys. Rev.}\ }\textbf {\bibinfo {volume} {102}},\ \bibinfo {pages}
  {1008} (\bibinfo {year} {1956})}\BibitemShut {NoStop}%
\bibitem [{\citenamefont {Bramwell}\ and\ \citenamefont
  {Gingras}(2001)}]{BramwellGingras2001}%
  \BibitemOpen
  \bibfield  {author} {\bibinfo {author} {\bibfnamefont {S.~T.}\ \bibnamefont
  {Bramwell}}\ and\ \bibinfo {author} {\bibfnamefont {M.~J.~P.}\ \bibnamefont
  {Gingras}},\ }\bibfield  {title} {\bibinfo {title} {Spin ice state in
  frustrated magnetic pyrochlore materials},\ }\href
  {https://doi.org/10.1126/science.1064761} {\bibfield  {journal} {\bibinfo
  {journal} {Science}\ }\textbf {\bibinfo {volume} {294}},\ \bibinfo {pages}
  {1495–1501} (\bibinfo {year} {2001})}\BibitemShut {NoStop}%
\bibitem [{\citenamefont {Castelnovo}\ \emph {et~al.}(2012)\citenamefont
  {Castelnovo}, \citenamefont {Moessner},\ and\ \citenamefont
  {Sondhi}}]{Castelnovo2012}%
  \BibitemOpen
  \bibfield  {author} {\bibinfo {author} {\bibfnamefont {C.}~\bibnamefont
  {Castelnovo}}, \bibinfo {author} {\bibfnamefont {R.}~\bibnamefont
  {Moessner}},\ and\ \bibinfo {author} {\bibfnamefont {S.}~\bibnamefont
  {Sondhi}},\ }\bibfield  {title} {\bibinfo {title} {Spin ice,
  fractionalization, and topological order},\ }\href
  {https://doi.org/10.1146/annurev-conmatphys-020911-125058} {\bibfield
  {journal} {\bibinfo  {journal} {Annual Review of Condensed Matter Physics}\
  }\textbf {\bibinfo {volume} {3}},\ \bibinfo {pages} {35–55} (\bibinfo
  {year} {2012})}\BibitemShut {NoStop}%
\bibitem [{\citenamefont {Bennemann}\ \emph {et~al.}(1999)\citenamefont
  {Bennemann}, \citenamefont {Donati}, \citenamefont {Baschnagel},\ and\
  \citenamefont {Glotzer}}]{Bennemann1999}%
  \BibitemOpen
  \bibfield  {author} {\bibinfo {author} {\bibfnamefont {C.}~\bibnamefont
  {Bennemann}}, \bibinfo {author} {\bibfnamefont {C.}~\bibnamefont {Donati}},
  \bibinfo {author} {\bibfnamefont {J.}~\bibnamefont {Baschnagel}},\ and\
  \bibinfo {author} {\bibfnamefont {S.~C.}\ \bibnamefont {Glotzer}},\
  }\bibfield  {title} {\bibinfo {title} {Growing range of correlated motion in
  a polymer melt on cooling towards the glass transition},\ }\href
  {https://doi.org/10.1038/20406} {\bibfield  {journal} {\bibinfo  {journal}
  {Nature}\ }\textbf {\bibinfo {volume} {399}},\ \bibinfo {pages} {246–249}
  (\bibinfo {year} {1999})}\BibitemShut {NoStop}%
\bibitem [{\citenamefont {Berthier}\ \emph {et~al.}(2005)\citenamefont
  {Berthier}, \citenamefont {Biroli}, \citenamefont {Bouchaud}, \citenamefont
  {Cipelletti}, \citenamefont {Masri}, \citenamefont {L'H{\^o}te},
  \citenamefont {Ladieu},\ and\ \citenamefont {Pierno}}]{berthier2005science}%
  \BibitemOpen
  \bibfield  {author} {\bibinfo {author} {\bibfnamefont {L.}~\bibnamefont
  {Berthier}}, \bibinfo {author} {\bibfnamefont {G.}~\bibnamefont {Biroli}},
  \bibinfo {author} {\bibfnamefont {J.-P.}\ \bibnamefont {Bouchaud}}, \bibinfo
  {author} {\bibfnamefont {L.}~\bibnamefont {Cipelletti}}, \bibinfo {author}
  {\bibfnamefont {D.~E.}\ \bibnamefont {Masri}}, \bibinfo {author}
  {\bibfnamefont {D.}~\bibnamefont {L'H{\^o}te}}, \bibinfo {author}
  {\bibfnamefont {F.}~\bibnamefont {Ladieu}},\ and\ \bibinfo {author}
  {\bibfnamefont {M.}~\bibnamefont {Pierno}},\ }\bibfield  {title} {\bibinfo
  {title} {Direct experimental evidence of a growing length scale accompanying
  the glass transition},\ }\href@noop {} {\bibfield  {journal} {\bibinfo
  {journal} {Science}\ }\textbf {\bibinfo {volume} {310}},\ \bibinfo {pages}
  {1797} (\bibinfo {year} {2005})}\BibitemShut {NoStop}%
\bibitem [{\citenamefont {Samarakoon}\ \emph {et~al.}(2022)\citenamefont
  {Samarakoon}, \citenamefont {Grigera}, \citenamefont {Tennant}, \citenamefont
  {Kirste}, \citenamefont {Klemke}, \citenamefont {Strehlow}, \citenamefont
  {Meissner}, \citenamefont {Hallén}, \citenamefont {Jaubert}, \citenamefont
  {Castelnovo},\ and\ \citenamefont
  {Moessner}}]{Samarakoon2022_anomalous_noise}%
  \BibitemOpen
  \bibfield  {author} {\bibinfo {author} {\bibfnamefont {A.~M.}\ \bibnamefont
  {Samarakoon}}, \bibinfo {author} {\bibfnamefont {S.~A.}\ \bibnamefont
  {Grigera}}, \bibinfo {author} {\bibfnamefont {D.~A.}\ \bibnamefont
  {Tennant}}, \bibinfo {author} {\bibfnamefont {A.}~\bibnamefont {Kirste}},
  \bibinfo {author} {\bibfnamefont {B.}~\bibnamefont {Klemke}}, \bibinfo
  {author} {\bibfnamefont {P.}~\bibnamefont {Strehlow}}, \bibinfo {author}
  {\bibfnamefont {M.}~\bibnamefont {Meissner}}, \bibinfo {author}
  {\bibfnamefont {J.~N.}\ \bibnamefont {Hallén}}, \bibinfo {author}
  {\bibfnamefont {L.}~\bibnamefont {Jaubert}}, \bibinfo {author} {\bibfnamefont
  {C.}~\bibnamefont {Castelnovo}},\ and\ \bibinfo {author} {\bibfnamefont
  {R.}~\bibnamefont {Moessner}},\ }\bibfield  {title} {\bibinfo {title}
  {Anomalous magnetic noise in an imperfectly flat landscape in the topological
  magnet $\mathrm{Dy_2Ti_2O_7}$},\ }\bibfield  {journal} {\bibinfo  {journal}
  {Proceedings of the National Academy of Sciences}\ }\textbf {\bibinfo
  {volume} {119}},\ \href {https://doi.org/10.1073/pnas.2117453119}
  {10.1073/pnas.2117453119} (\bibinfo {year} {2022})\BibitemShut {NoStop}%
\bibitem [{\citenamefont {Chakraborty}\ \emph {et~al.}(2026)\citenamefont
  {Chakraborty}, \citenamefont {Heyl},\ and\ \citenamefont
  {Moessner}}]{Chakraborty25}%
  \BibitemOpen
  \bibfield  {author} {\bibinfo {author} {\bibfnamefont {N.}~\bibnamefont
  {Chakraborty}}, \bibinfo {author} {\bibfnamefont {M.}~\bibnamefont {Heyl}},\
  and\ \bibinfo {author} {\bibfnamefont {R.}~\bibnamefont {Moessner}},\
  }\bibfield  {title} {\bibinfo {title} {Fractional diffusion without disorder
  in two dimensions},\ }\href {https://doi.org/10.1103/nbfk-s77d} {\bibfield
  {journal} {\bibinfo  {journal} {Phys. Rev. Res.}\ }\textbf {\bibinfo {volume}
  {8}},\ \bibinfo {pages} {033118} (\bibinfo {year} {2026})}\BibitemShut
  {NoStop}%
\bibitem [{\citenamefont {Snyder}\ \emph {et~al.}(2004)\citenamefont {Snyder},
  \citenamefont {Ueland}, \citenamefont {Slusky}, \citenamefont {Karunadasa},
  \citenamefont {Cava},\ and\ \citenamefont {Schiffer}}]{Snyder2004}%
  \BibitemOpen
  \bibfield  {author} {\bibinfo {author} {\bibfnamefont {J.}~\bibnamefont
  {Snyder}}, \bibinfo {author} {\bibfnamefont {B.~G.}\ \bibnamefont {Ueland}},
  \bibinfo {author} {\bibfnamefont {J.~S.}\ \bibnamefont {Slusky}}, \bibinfo
  {author} {\bibfnamefont {H.}~\bibnamefont {Karunadasa}}, \bibinfo {author}
  {\bibfnamefont {R.~J.}\ \bibnamefont {Cava}},\ and\ \bibinfo {author}
  {\bibfnamefont {P.}~\bibnamefont {Schiffer}},\ }\bibfield  {title} {\bibinfo
  {title} {Low-temperature spin freezing in the
  ${\mathrm{dy}}_{2}{\mathrm{ti}}_{2}{\mathrm{o}}_{7}$ spin ice},\ }\href
  {https://doi.org/10.1103/PhysRevB.69.064414} {\bibfield  {journal} {\bibinfo
  {journal} {Phys. Rev. B}\ }\textbf {\bibinfo {volume} {69}},\ \bibinfo
  {pages} {064414} (\bibinfo {year} {2004})}\BibitemShut {NoStop}%
\bibitem [{\citenamefont {Wegner}(1971)}]{Wegner1971}%
  \BibitemOpen
  \bibfield  {author} {\bibinfo {author} {\bibfnamefont {F.~J.}\ \bibnamefont
  {Wegner}},\ }\bibfield  {title} {\bibinfo {title} {Duality in generalized
  ising models and phase transitions without local order parameters},\ }\href
  {https://doi.org/10.1063/1.1665530} {\bibfield  {journal} {\bibinfo
  {journal} {Journal of Mathematical Physics}\ }\textbf {\bibinfo {volume}
  {12}},\ \bibinfo {pages} {2259–2272} (\bibinfo {year} {1971})}\BibitemShut
  {NoStop}%
\bibitem [{\citenamefont {Wilson}(1974)}]{Wilson1974}%
  \BibitemOpen
  \bibfield  {author} {\bibinfo {author} {\bibfnamefont {K.~G.}\ \bibnamefont
  {Wilson}},\ }\bibfield  {title} {\bibinfo {title} {Confinement of quarks},\
  }\href {https://doi.org/10.1103/PhysRevD.10.2445} {\bibfield  {journal}
  {\bibinfo  {journal} {Phys. Rev. D}\ }\textbf {\bibinfo {volume} {10}},\
  \bibinfo {pages} {2445} (\bibinfo {year} {1974})}\BibitemShut {NoStop}%
\bibitem [{\citenamefont {Fredenhagen}\ and\ \citenamefont
  {Marcu}(1986)}]{FredenhagenMarcu1986}%
  \BibitemOpen
  \bibfield  {author} {\bibinfo {author} {\bibfnamefont {K.}~\bibnamefont
  {Fredenhagen}}\ and\ \bibinfo {author} {\bibfnamefont {M.}~\bibnamefont
  {Marcu}},\ }\bibfield  {title} {\bibinfo {title} {Confinement criterion for
  qcd with dynamical quarks},\ }\href
  {https://doi.org/10.1103/PhysRevLett.56.223} {\bibfield  {journal} {\bibinfo
  {journal} {Phys. Rev. Lett.}\ }\textbf {\bibinfo {volume} {56}},\ \bibinfo
  {pages} {223} (\bibinfo {year} {1986})}\BibitemShut {NoStop}%
\bibitem [{\citenamefont {Gregor}\ \emph {et~al.}(2011)\citenamefont {Gregor},
  \citenamefont {Huse}, \citenamefont {Moessner},\ and\ \citenamefont
  {Sondhi}}]{Gregor2011}%
  \BibitemOpen
  \bibfield  {author} {\bibinfo {author} {\bibfnamefont {K.}~\bibnamefont
  {Gregor}}, \bibinfo {author} {\bibfnamefont {D.~A.}\ \bibnamefont {Huse}},
  \bibinfo {author} {\bibfnamefont {R.}~\bibnamefont {Moessner}},\ and\
  \bibinfo {author} {\bibfnamefont {S.~L.}\ \bibnamefont {Sondhi}},\ }\bibfield
   {title} {\bibinfo {title} {Diagnosing deconfinement and topological order},\
  }\href {https://doi.org/10.1088/1367-2630/13/2/025009} {\bibfield  {journal}
  {\bibinfo  {journal} {New Journal of Physics}\ }\textbf {\bibinfo {volume}
  {13}},\ \bibinfo {pages} {025009} (\bibinfo {year} {2011})}\BibitemShut
  {NoStop}%
\bibitem [{\citenamefont {Moessner}\ \emph {et~al.}(2004)\citenamefont
  {Moessner}, \citenamefont {Tchernyshyov},\ and\ \citenamefont
  {Sondhi}}]{Moessner2004PlanarPyrochlore}%
  \BibitemOpen
  \bibfield  {author} {\bibinfo {author} {\bibfnamefont {R.}~\bibnamefont
  {Moessner}}, \bibinfo {author} {\bibfnamefont {O.}~\bibnamefont
  {Tchernyshyov}},\ and\ \bibinfo {author} {\bibfnamefont {S.~L.}\ \bibnamefont
  {Sondhi}},\ }\bibfield  {title} {\bibinfo {title} {Planar pyrochlore, quantum
  ice and sliding ice},\ }\href
  {https://doi.org/10.1023/b:joss.0000037247.54022.62} {\bibfield  {journal}
  {\bibinfo  {journal} {Journal of Statistical Physics}\ }\textbf {\bibinfo
  {volume} {116}},\ \bibinfo {pages} {755–772} (\bibinfo {year}
  {2004})}\BibitemShut {NoStop}%
\bibitem [{\citenamefont {Cech}\ \emph {et~al.}(2026)\citenamefont {Cech},
  \citenamefont {Lesanovsky},\ and\ \citenamefont
  {Carollo}}]{cech2026glassydynamicssoftenedkinetic}%
  \BibitemOpen
  \bibfield  {author} {\bibinfo {author} {\bibfnamefont {M.}~\bibnamefont
  {Cech}}, \bibinfo {author} {\bibfnamefont {I.}~\bibnamefont {Lesanovsky}},\
  and\ \bibinfo {author} {\bibfnamefont {F.}~\bibnamefont {Carollo}},\ }\href
  {https://arxiv.org/abs/2608.19335} {\bibinfo {title} {Glassy dynamics with
  softened kinetic constraints on a noisy quantum computer}} (\bibinfo {year}
  {2026}),\ \Eprint {https://arxiv.org/abs/2608.19335} {arXiv:2608.19335
  [quant-ph]} \BibitemShut {NoStop}%
\bibitem [{\citenamefont {Li}\ \emph {et~al.}(2026)\citenamefont {Li},
  \citenamefont {Bertini}, \citenamefont {Garrahan},\ and\ \citenamefont
  {Jack}}]{Li2026quantumeast}%
  \BibitemOpen
  \bibfield  {author} {\bibinfo {author} {\bibfnamefont {J.}~\bibnamefont
  {Li}}, \bibinfo {author} {\bibfnamefont {B.}~\bibnamefont {Bertini}},
  \bibinfo {author} {\bibfnamefont {J.~P.}\ \bibnamefont {Garrahan}},\ and\
  \bibinfo {author} {\bibfnamefont {R.~L.}\ \bibnamefont {Jack}},\ }\bibfield
  {title} {\bibinfo {title} {Exact large deviations and emergent long-range
  correlations in sequential quantum east circuits},\ }\href
  {https://doi.org/10.1103/72kx-56lt} {\bibfield  {journal} {\bibinfo
  {journal} {Phys. Rev. B}\ }\textbf {\bibinfo {volume} {113}},\ \bibinfo
  {pages} {L100305} (\bibinfo {year} {2026})}\BibitemShut {NoStop}%
\bibitem [{\citenamefont {Pretko}\ \emph {et~al.}(2020)\citenamefont {Pretko},
  \citenamefont {Chen},\ and\ \citenamefont {You}}]{Pretko2020}%
  \BibitemOpen
  \bibfield  {author} {\bibinfo {author} {\bibfnamefont {M.}~\bibnamefont
  {Pretko}}, \bibinfo {author} {\bibfnamefont {X.}~\bibnamefont {Chen}},\ and\
  \bibinfo {author} {\bibfnamefont {Y.}~\bibnamefont {You}},\ }\bibfield
  {title} {\bibinfo {title} {Fracton phases of matter},\ }\href
  {https://doi.org/10.1142/S0217751X20300033} {\bibfield  {journal} {\bibinfo
  {journal} {International Journal of Modern Physics A}\ }\textbf {\bibinfo
  {volume} {35}},\ \bibinfo {pages} {2030003} (\bibinfo {year} {2020})},\
  \Eprint {https://arxiv.org/abs/https://doi.org/10.1142/S0217751X20300033}
  {https://doi.org/10.1142/S0217751X20300033} \BibitemShut {NoStop}%
\bibitem [{\citenamefont {Kitaev}(2006)}]{KITAEV2006}%
  \BibitemOpen
  \bibfield  {author} {\bibinfo {author} {\bibfnamefont {A.}~\bibnamefont
  {Kitaev}},\ }\bibfield  {title} {\bibinfo {title} {Anyons in an exactly
  solved model and beyond},\ }\href
  {https://doi.org/https://doi.org/10.1016/j.aop.2005.10.005} {\bibfield
  {journal} {\bibinfo  {journal} {Annals of Physics}\ }\textbf {\bibinfo
  {volume} {321}},\ \bibinfo {pages} {2} (\bibinfo {year} {2006})},\ \bibinfo
  {note} {january Special Issue}\BibitemShut {NoStop}%
\bibitem [{\citenamefont {Hermele}\ \emph {et~al.}(2004)\citenamefont
  {Hermele}, \citenamefont {Senthil}, \citenamefont {Fisher}, \citenamefont
  {Lee}, \citenamefont {Nagaosa},\ and\ \citenamefont
  {Wen}}]{Hermele2004DiracQSL}%
  \BibitemOpen
  \bibfield  {author} {\bibinfo {author} {\bibfnamefont {M.}~\bibnamefont
  {Hermele}}, \bibinfo {author} {\bibfnamefont {T.}~\bibnamefont {Senthil}},
  \bibinfo {author} {\bibfnamefont {M.~P.~A.}\ \bibnamefont {Fisher}}, \bibinfo
  {author} {\bibfnamefont {P.~A.}\ \bibnamefont {Lee}}, \bibinfo {author}
  {\bibfnamefont {N.}~\bibnamefont {Nagaosa}},\ and\ \bibinfo {author}
  {\bibfnamefont {X.-G.}\ \bibnamefont {Wen}},\ }\bibfield  {title} {\bibinfo
  {title} {Stability of $u(1)$ spin liquids in two dimensions},\ }\href
  {https://doi.org/10.1103/PhysRevB.70.214437} {\bibfield  {journal} {\bibinfo
  {journal} {Phys. Rev. B}\ }\textbf {\bibinfo {volume} {70}},\ \bibinfo
  {pages} {214437} (\bibinfo {year} {2004})}\BibitemShut {NoStop}%
\bibitem [{\citenamefont {Neethirajan}\ \emph {et~al.}(2023)\citenamefont
  {Neethirajan}, \citenamefont {Hache}, \citenamefont {Paone}, \citenamefont
  {Pinto}, \citenamefont {Denisenko}, \citenamefont {St{\"o}hr}, \citenamefont
  {Udvarhelyi}, \citenamefont {Pershin}, \citenamefont {Gali}, \citenamefont
  {Wrachtrup}, \citenamefont {Kern},\ and\ \citenamefont
  {Singha}}]{Neethirajan2023NV}%
  \BibitemOpen
  \bibfield  {author} {\bibinfo {author} {\bibfnamefont {J.~N.}\ \bibnamefont
  {Neethirajan}}, \bibinfo {author} {\bibfnamefont {T.}~\bibnamefont {Hache}},
  \bibinfo {author} {\bibfnamefont {D.}~\bibnamefont {Paone}}, \bibinfo
  {author} {\bibfnamefont {D.}~\bibnamefont {Pinto}}, \bibinfo {author}
  {\bibfnamefont {A.}~\bibnamefont {Denisenko}}, \bibinfo {author}
  {\bibfnamefont {R.}~\bibnamefont {St{\"o}hr}}, \bibinfo {author}
  {\bibfnamefont {P.}~\bibnamefont {Udvarhelyi}}, \bibinfo {author}
  {\bibfnamefont {A.}~\bibnamefont {Pershin}}, \bibinfo {author} {\bibfnamefont
  {A.}~\bibnamefont {Gali}}, \bibinfo {author} {\bibfnamefont {J.}~\bibnamefont
  {Wrachtrup}}, \bibinfo {author} {\bibfnamefont {K.}~\bibnamefont {Kern}},\
  and\ \bibinfo {author} {\bibfnamefont {A.}~\bibnamefont {Singha}},\
  }\bibfield  {title} {\bibinfo {title} {Controlled surface modification to
  revive shallow nv– centers},\ }\href
  {https://doi.org/10.1021/acs.nanolett.2c04733} {\bibfield  {journal}
  {\bibinfo  {journal} {Nano Letters}\ }\textbf {\bibinfo {volume} {23}},\
  \bibinfo {pages} {2563} (\bibinfo {year} {2023})},\ \Eprint
  {https://arxiv.org/abs/https://pubs.acs.org/nalefd/article-pdf/23/7/2563/2637237/nl2c04733.pdf}
  {https://pubs.acs.org/nalefd/article-pdf/23/7/2563/2637237/nl2c04733.pdf}
  \BibitemShut {NoStop}%
\bibitem [{\citenamefont {Rovny}\ \emph {et~al.}(2024)\citenamefont {Rovny},
  \citenamefont {Gopalakrishnan}, \citenamefont {Jayich}, \citenamefont
  {Maletinsky}, \citenamefont {Demler},\ and\ \citenamefont
  {de~Leon}}]{Rovny2024}%
  \BibitemOpen
  \bibfield  {author} {\bibinfo {author} {\bibfnamefont {J.}~\bibnamefont
  {Rovny}}, \bibinfo {author} {\bibfnamefont {S.}~\bibnamefont
  {Gopalakrishnan}}, \bibinfo {author} {\bibfnamefont {A.~C.~B.}\ \bibnamefont
  {Jayich}}, \bibinfo {author} {\bibfnamefont {P.}~\bibnamefont {Maletinsky}},
  \bibinfo {author} {\bibfnamefont {E.}~\bibnamefont {Demler}},\ and\ \bibinfo
  {author} {\bibfnamefont {N.~P.}\ \bibnamefont {de~Leon}},\ }\bibfield
  {title} {\bibinfo {title} {Nanoscale diamond quantum sensors for many-body
  physics},\ }\href {https://doi.org/10.1038/s42254-024-00775-4} {\bibfield
  {journal} {\bibinfo  {journal} {Nature Reviews Physics}\ }\textbf {\bibinfo
  {volume} {6}},\ \bibinfo {pages} {753} (\bibinfo {year} {2024})}\BibitemShut
  {NoStop}%
\bibitem [{\citenamefont {Aidelsburger}\ \emph {et~al.}(2021)\citenamefont
  {Aidelsburger}, \citenamefont {Barbiero}, \citenamefont {Bermudez},
  \citenamefont {Chanda}, \citenamefont {Dauphin}, \citenamefont
  {González-Cuadra}, \citenamefont {Grzybowski}, \citenamefont {Hands},
  \citenamefont {Jendrzejewski}, \citenamefont {Jünemann}, \citenamefont
  {Juzeliūnas}, \citenamefont {Kasper}, \citenamefont {Piga}, \citenamefont
  {Ran}, \citenamefont {Rizzi}, \citenamefont {Sierra}, \citenamefont
  {Tagliacozzo}, \citenamefont {Tirrito}, \citenamefont {Zache}, \citenamefont
  {Zakrzewski}, \citenamefont {Zohar},\ and\ \citenamefont
  {Lewenstein}}]{Aidelsburger2021}%
  \BibitemOpen
  \bibfield  {author} {\bibinfo {author} {\bibfnamefont {M.}~\bibnamefont
  {Aidelsburger}}, \bibinfo {author} {\bibfnamefont {L.}~\bibnamefont
  {Barbiero}}, \bibinfo {author} {\bibfnamefont {A.}~\bibnamefont {Bermudez}},
  \bibinfo {author} {\bibfnamefont {T.}~\bibnamefont {Chanda}}, \bibinfo
  {author} {\bibfnamefont {A.}~\bibnamefont {Dauphin}}, \bibinfo {author}
  {\bibfnamefont {D.}~\bibnamefont {González-Cuadra}}, \bibinfo {author}
  {\bibfnamefont {P.~R.}\ \bibnamefont {Grzybowski}}, \bibinfo {author}
  {\bibfnamefont {S.}~\bibnamefont {Hands}}, \bibinfo {author} {\bibfnamefont
  {F.}~\bibnamefont {Jendrzejewski}}, \bibinfo {author} {\bibfnamefont
  {J.}~\bibnamefont {Jünemann}}, \bibinfo {author} {\bibfnamefont
  {G.}~\bibnamefont {Juzeliūnas}}, \bibinfo {author} {\bibfnamefont
  {V.}~\bibnamefont {Kasper}}, \bibinfo {author} {\bibfnamefont
  {A.}~\bibnamefont {Piga}}, \bibinfo {author} {\bibfnamefont {S.-J.}\
  \bibnamefont {Ran}}, \bibinfo {author} {\bibfnamefont {M.}~\bibnamefont
  {Rizzi}}, \bibinfo {author} {\bibfnamefont {G.}~\bibnamefont {Sierra}},
  \bibinfo {author} {\bibfnamefont {L.}~\bibnamefont {Tagliacozzo}}, \bibinfo
  {author} {\bibfnamefont {E.}~\bibnamefont {Tirrito}}, \bibinfo {author}
  {\bibfnamefont {T.~V.}\ \bibnamefont {Zache}}, \bibinfo {author}
  {\bibfnamefont {J.}~\bibnamefont {Zakrzewski}}, \bibinfo {author}
  {\bibfnamefont {E.}~\bibnamefont {Zohar}},\ and\ \bibinfo {author}
  {\bibfnamefont {M.}~\bibnamefont {Lewenstein}},\ }\bibfield  {title}
  {\bibinfo {title} {Cold atoms meet lattice gauge theory},\ }\href
  {https://doi.org/10.1098/rsta.2021.0064} {\bibfield  {journal} {\bibinfo
  {journal} {Philosophical Transactions of the Royal Society A: Mathematical,
  Physical and Engineering Sciences}\ }\textbf {\bibinfo {volume} {380}},\
  \bibinfo {pages} {20210064} (\bibinfo {year} {2021})},\ \Eprint
  {https://arxiv.org/abs/https://royalsocietypublishing.org/rsta/article-pdf/doi/10.1098/rsta.2021.0064/1322528/rsta.2021.0064.pdf}
  {https://royalsocietypublishing.org/rsta/article-pdf/doi/10.1098/rsta.2021.0064/1322528/rsta.2021.0064.pdf}
  \BibitemShut {NoStop}%
\bibitem [{\citenamefont {Halimeh}\ \emph {et~al.}(2025)\citenamefont
  {Halimeh}, \citenamefont {Aidelsburger}, \citenamefont {Grusdt},
  \citenamefont {Hauke},\ and\ \citenamefont {Yang}}]{Halimeh2025}%
  \BibitemOpen
  \bibfield  {author} {\bibinfo {author} {\bibfnamefont {J.~C.}\ \bibnamefont
  {Halimeh}}, \bibinfo {author} {\bibfnamefont {M.}~\bibnamefont
  {Aidelsburger}}, \bibinfo {author} {\bibfnamefont {F.}~\bibnamefont
  {Grusdt}}, \bibinfo {author} {\bibfnamefont {P.}~\bibnamefont {Hauke}},\ and\
  \bibinfo {author} {\bibfnamefont {B.}~\bibnamefont {Yang}},\ }\bibfield
  {title} {\bibinfo {title} {Cold-atom quantum simulators of gauge theories},\
  }\href {https://doi.org/10.1038/s41567-024-02721-8} {\bibfield  {journal}
  {\bibinfo  {journal} {Nature Physics}\ }\textbf {\bibinfo {volume} {21}},\
  \bibinfo {pages} {25–36} (\bibinfo {year} {2025})}\BibitemShut {NoStop}%
\bibitem [{\citenamefont {González-Cuadra}\ \emph {et~al.}(2025)\citenamefont
  {González-Cuadra}, \citenamefont {Hamdan}, \citenamefont {Zache},
  \citenamefont {Braverman}, \citenamefont {Kornjača}, \citenamefont {Lukin},
  \citenamefont {Cantú}, \citenamefont {Liu}, \citenamefont {Wang},
  \citenamefont {Keesling}, \citenamefont {Lukin}, \citenamefont {Zoller},\
  and\ \citenamefont {Bylinskii}}]{GonzalezCuadra2025}%
  \BibitemOpen
  \bibfield  {author} {\bibinfo {author} {\bibfnamefont {D.}~\bibnamefont
  {González-Cuadra}}, \bibinfo {author} {\bibfnamefont {M.}~\bibnamefont
  {Hamdan}}, \bibinfo {author} {\bibfnamefont {T.~V.}\ \bibnamefont {Zache}},
  \bibinfo {author} {\bibfnamefont {B.}~\bibnamefont {Braverman}}, \bibinfo
  {author} {\bibfnamefont {M.}~\bibnamefont {Kornjača}}, \bibinfo {author}
  {\bibfnamefont {A.}~\bibnamefont {Lukin}}, \bibinfo {author} {\bibfnamefont
  {S.~H.}\ \bibnamefont {Cantú}}, \bibinfo {author} {\bibfnamefont
  {F.}~\bibnamefont {Liu}}, \bibinfo {author} {\bibfnamefont {S.-T.}\
  \bibnamefont {Wang}}, \bibinfo {author} {\bibfnamefont {A.}~\bibnamefont
  {Keesling}}, \bibinfo {author} {\bibfnamefont {M.~D.}\ \bibnamefont {Lukin}},
  \bibinfo {author} {\bibfnamefont {P.}~\bibnamefont {Zoller}},\ and\ \bibinfo
  {author} {\bibfnamefont {A.}~\bibnamefont {Bylinskii}},\ }\bibfield  {title}
  {\bibinfo {title} {Observation of string breaking on a (2 + 1)d rydberg
  quantum simulator},\ }\href {https://doi.org/10.1038/s41586-025-09051-6}
  {\bibfield  {journal} {\bibinfo  {journal} {Nature}\ }\textbf {\bibinfo
  {volume} {642}},\ \bibinfo {pages} {321–326} (\bibinfo {year}
  {2025})}\BibitemShut {NoStop}%
\bibitem [{\citenamefont {Meth}\ \emph {et~al.}(2025)\citenamefont {Meth},
  \citenamefont {Zhang}, \citenamefont {Haase}, \citenamefont {Edmunds},
  \citenamefont {Postler}, \citenamefont {Jena}, \citenamefont {Steiner},
  \citenamefont {Dellantonio}, \citenamefont {Blatt}, \citenamefont {Zoller},
  \citenamefont {Monz}, \citenamefont {Schindler}, \citenamefont {Muschik},\
  and\ \citenamefont {Ringbauer}}]{Meth2025}%
  \BibitemOpen
  \bibfield  {author} {\bibinfo {author} {\bibfnamefont {M.}~\bibnamefont
  {Meth}}, \bibinfo {author} {\bibfnamefont {J.}~\bibnamefont {Zhang}},
  \bibinfo {author} {\bibfnamefont {J.~F.}\ \bibnamefont {Haase}}, \bibinfo
  {author} {\bibfnamefont {C.}~\bibnamefont {Edmunds}}, \bibinfo {author}
  {\bibfnamefont {L.}~\bibnamefont {Postler}}, \bibinfo {author} {\bibfnamefont
  {A.~J.}\ \bibnamefont {Jena}}, \bibinfo {author} {\bibfnamefont
  {A.}~\bibnamefont {Steiner}}, \bibinfo {author} {\bibfnamefont
  {L.}~\bibnamefont {Dellantonio}}, \bibinfo {author} {\bibfnamefont
  {R.}~\bibnamefont {Blatt}}, \bibinfo {author} {\bibfnamefont
  {P.}~\bibnamefont {Zoller}}, \bibinfo {author} {\bibfnamefont
  {T.}~\bibnamefont {Monz}}, \bibinfo {author} {\bibfnamefont {P.}~\bibnamefont
  {Schindler}}, \bibinfo {author} {\bibfnamefont {C.}~\bibnamefont {Muschik}},\
  and\ \bibinfo {author} {\bibfnamefont {M.}~\bibnamefont {Ringbauer}},\
  }\bibfield  {title} {\bibinfo {title} {Simulating two-dimensional lattice
  gauge theories on a qudit quantum computer},\ }\href
  {https://doi.org/10.1038/s41567-025-02797-w} {\bibfield  {journal} {\bibinfo
  {journal} {Nature Physics}\ }\textbf {\bibinfo {volume} {21}},\ \bibinfo
  {pages} {570–576} (\bibinfo {year} {2025})}\BibitemShut {NoStop}%
\bibitem [{\citenamefont {Semeghini}\ \emph {et~al.}(2021)\citenamefont
  {Semeghini}, \citenamefont {Levine}, \citenamefont {Keesling}, \citenamefont
  {Ebadi}, \citenamefont {Wang}, \citenamefont {Bluvstein}, \citenamefont
  {Verresen}, \citenamefont {Pichler}, \citenamefont {Kalinowski},
  \citenamefont {Samajdar}, \citenamefont {Omran}, \citenamefont {Sachdev},
  \citenamefont {Vishwanath}, \citenamefont {Greiner}, \citenamefont
  {Vuletić},\ and\ \citenamefont {Lukin}}]{Semeghini2021}%
  \BibitemOpen
  \bibfield  {author} {\bibinfo {author} {\bibfnamefont {G.}~\bibnamefont
  {Semeghini}}, \bibinfo {author} {\bibfnamefont {H.}~\bibnamefont {Levine}},
  \bibinfo {author} {\bibfnamefont {A.}~\bibnamefont {Keesling}}, \bibinfo
  {author} {\bibfnamefont {S.}~\bibnamefont {Ebadi}}, \bibinfo {author}
  {\bibfnamefont {T.~T.}\ \bibnamefont {Wang}}, \bibinfo {author}
  {\bibfnamefont {D.}~\bibnamefont {Bluvstein}}, \bibinfo {author}
  {\bibfnamefont {R.}~\bibnamefont {Verresen}}, \bibinfo {author}
  {\bibfnamefont {H.}~\bibnamefont {Pichler}}, \bibinfo {author} {\bibfnamefont
  {M.}~\bibnamefont {Kalinowski}}, \bibinfo {author} {\bibfnamefont
  {R.}~\bibnamefont {Samajdar}}, \bibinfo {author} {\bibfnamefont
  {A.}~\bibnamefont {Omran}}, \bibinfo {author} {\bibfnamefont
  {S.}~\bibnamefont {Sachdev}}, \bibinfo {author} {\bibfnamefont
  {A.}~\bibnamefont {Vishwanath}}, \bibinfo {author} {\bibfnamefont
  {M.}~\bibnamefont {Greiner}}, \bibinfo {author} {\bibfnamefont
  {V.}~\bibnamefont {Vuletić}},\ and\ \bibinfo {author} {\bibfnamefont
  {M.~D.}\ \bibnamefont {Lukin}},\ }\bibfield  {title} {\bibinfo {title}
  {Probing topological spin liquids on a programmable quantum simulator},\
  }\href {https://doi.org/10.1126/science.abi8794} {\bibfield  {journal}
  {\bibinfo  {journal} {Science}\ }\textbf {\bibinfo {volume} {374}},\ \bibinfo
  {pages} {1242–1247} (\bibinfo {year} {2021})}\BibitemShut {NoStop}%
\bibitem [{\citenamefont {Hohenberg}\ and\ \citenamefont
  {Halperin}(1977)}]{HohenbergHalperin1977}%
  \BibitemOpen
  \bibfield  {author} {\bibinfo {author} {\bibfnamefont {P.~C.}\ \bibnamefont
  {Hohenberg}}\ and\ \bibinfo {author} {\bibfnamefont {B.~I.}\ \bibnamefont
  {Halperin}},\ }\bibfield  {title} {\bibinfo {title} {Theory of dynamic
  critical phenomena},\ }\href {https://doi.org/10.1103/RevModPhys.49.435}
  {\bibfield  {journal} {\bibinfo  {journal} {Rev. Mod. Phys.}\ }\textbf
  {\bibinfo {volume} {49}},\ \bibinfo {pages} {435} (\bibinfo {year}
  {1977})}\BibitemShut {NoStop}%
\bibitem [{\citenamefont {Agrawal}\ \emph {et~al.}(2025)\citenamefont
  {Agrawal}, \citenamefont {Cugliandolo}, \citenamefont {Faoro}, \citenamefont
  {Ioffe},\ and\ \citenamefont {Picco}}]{Agrawal2025}%
  \BibitemOpen
  \bibfield  {author} {\bibinfo {author} {\bibfnamefont {R.}~\bibnamefont
  {Agrawal}}, \bibinfo {author} {\bibfnamefont {L.~F.}\ \bibnamefont
  {Cugliandolo}}, \bibinfo {author} {\bibfnamefont {L.}~\bibnamefont {Faoro}},
  \bibinfo {author} {\bibfnamefont {L.~B.}\ \bibnamefont {Ioffe}},\ and\
  \bibinfo {author} {\bibfnamefont {M.}~\bibnamefont {Picco}},\ }\bibfield
  {title} {\bibinfo {title} {Geometric phase transition of the
  three-dimensional ${\mathbb{z}}_{2}$ lattice gauge model},\ }\href
  {https://doi.org/10.1103/33q3-g68k} {\bibfield  {journal} {\bibinfo
  {journal} {Phys. Rev. Lett.}\ }\textbf {\bibinfo {volume} {135}},\ \bibinfo
  {pages} {120601} (\bibinfo {year} {2025})}\BibitemShut {NoStop}%
\bibitem [{\citenamefont {Kogut}(1979)}]{Kogut1979}%
  \BibitemOpen
  \bibfield  {author} {\bibinfo {author} {\bibfnamefont {J.~B.}\ \bibnamefont
  {Kogut}},\ }\bibfield  {title} {\bibinfo {title} {An introduction to lattice
  gauge theory and spin systems},\ }\href
  {https://doi.org/10.1103/RevModPhys.51.659} {\bibfield  {journal} {\bibinfo
  {journal} {Rev. Mod. Phys.}\ }\textbf {\bibinfo {volume} {51}},\ \bibinfo
  {pages} {659} (\bibinfo {year} {1979})}\BibitemShut {NoStop}%
\end{thebibliography}%

\end{document}